\documentclass[a4paper]{article}
\usepackage[utf8]{inputenc}

\usepackage{lipsum}
\usepackage{url}

\usepackage[T1]{fontenc}
\usepackage[utf8]{inputenc}
\usepackage[english]{babel}
\usepackage{times}
\usepackage[left=2cm, right=2cm, top=2cm,bottom=2cm]{geometry}
\usepackage{amsmath}
\usepackage{amssymb}
\usepackage{amsthm}
\usepackage{hyperref}
\usepackage{graphicx}
\usepackage{subfigure}
\usepackage{subcaption}
\usepackage{caption}
\usepackage{xcolor}
\usepackage{longtable}
\usepackage{verbatimbox}

\usepackage[title]{appendix}
\usepackage{bm}
\usepackage{empheq}
\usepackage{placeins}

\usepackage{xcolor}
\hypersetup{
colorlinks,
linkcolor={red!50!black},
citecolor={blue!50!black},
urlcolor={blue!80!black}
}

\usepackage{amsmath}
\usepackage{amssymb}
\usepackage{amsthm}
\usepackage{hyperref}
\usepackage{graphicx}
\usepackage{subcaption}
\usepackage{caption}
\usepackage{xcolor}

\usepackage{longtable}
\usepackage{verbatimbox}
\usepackage[title]{appendix}
\usepackage{bm}
\usepackage{empheq}
\usepackage{placeins}
\theoremstyle{plain}
\newtheorem{theorem}{Theorem}[section]

\newtheorem{remark}[theorem]{Remark}

\theoremstyle{definition}
\theoremstyle{remark}
\numberwithin{equation}{section}

\theoremstyle{plain}
\newtheorem{thm}{Theorem}%

\newtheorem{rem}[thm]{Remark}

\theoremstyle{definition} %

\DeclareMathOperator{\tr}{tr}

\DeclareMathOperator{\im}{im}

\usepackage{mathtools}
\usepackage{bm}
\usepackage{pgfplots}
\pgfplotsset{/pgf/number format/use comma,compat=newest}

\renewcommand\epsilon{\varepsilon}

\newcommand{\vect}[1]{\boldsymbol{#1}}
\newcommand{\tens}[1]{\mathsf{#1}}

\usepackage{subcaption}
\usepackage[small, sc]{titlesec}
\usepackage{array}

\usepackage{xcolor}
\hypersetup{
colorlinks,
linkcolor={red!50!black},
citecolor={blue!50!black},
urlcolor={blue!80!black}
}

\usepackage{csquotes}
\usepackage{natbib}

\usepackage{todonotes}

\renewcommand{\theta}{\vartheta}
\begin{document}

\title{\textsc{
        Loss of quasiconvexity at the boundary and crease nucleation in nonlinear elastic media
    }
}

\author{ \textsc{C.\ Lonati}\thanks{\href{mailto:clonati@sissa.it}{\texttt{clonati@sissa.it}}}$\quad\cdot\quad$\textsc{D.\ Riccobelli}\thanks{\href{mailto:driccobe@sissa.it}{
            \texttt{driccobe@sissa.it}}}
    \bigskip\\
    \normalsize mathLab, Mathematics Area, SISSA -- International School for Advanced Studies, Trieste, Italy.
}
\date{}

\maketitle
\begin{abstract}
    Creasing, namely the formation of localised furrows on the surface of compressed nonlinear elastic bodies, is a fundamentally nonlinear instability observed in a variety of phenomena, ranging from the geometrically constrained swelling of gels to brain morphogenesis. Its onset cannot be captured by classical incremental approaches, and its mathematical characterisation remains an open problem despite decades of research following the pioneering work of Biot. In this work, we investigate crease nucleation through quasiconvexity at the boundary, a necessary condition for a stationary point of the elastic energy functional to be a strong local minimiser. To this end, we construct localised crease-like perturbations consisting of a sharp fold connected to the base state through a transition zone. Since such perturbations lack the regularity required by the quasiconvexity theorem, we construct a sequence of smooth approximations that preserve incompressibility and global injectivity while ensuring convergence of the elastic energy. By numerically optimising these perturbations, we establish a sufficient criterion for the loss of strong local minimality in incompressible neo-Hookean materials under plane deformations. We find that quasiconvexity at the boundary is lost at a compressive stretch of 0.640, above both Biot's threshold and previously proposed nucleation criteria, and close to experimental and numerical observations of crease nucleation. Furthermore, relaxing the injectivity constraint yields energy-decreasing perturbations at even larger stretches, suggesting that finite element simulations that do not enforce material impenetrability may predict spurious instabilities.
\end{abstract}

\section{Introduction}
Elastic instabilities are key phenomena in nonlinear solid mechanics. They play a critical role in structural design and in describing a variety of phenomena that go beyond classical mechanics  \citep{li2012mechanics}.%

One of the first and most famous examples of elastic instability is \cite{Euler1744} buckling, where an elastic beam is destabilised by an axial load. Here, the existence of multiple solutions is a manifestation of the so-called geometric nonlinearities, i.e. nonlinear terms introduced to account for large displacements of the rod. Buckling instabilities are extensively studied not only in structures, but also in three-dimensional nonlinear elasticity.

The theory of incremental deformations is a powerful tool that provides a mathematical characterisation of buckling instabilities, see \citep{biot1939xliii,green1968theoretical} for a detailed discussion. This technique has been extensively applied in a variety of geometries and loading conditions \citep{ogden1997non,bigoni2012nonlinear}. It has also been extended to multiphysics systems.

Yet, remarkably, one of the simplest problems in nonlinear elasticity, namely the surface instability of a compressed elastic half-space \citep{flavin1963surface}, is still not fully understood. For an incompressible neo-Hookean material under plane-strain compression, \citet{biot1963surface} showed that the homogeneous state loses incremental stability at $\lambda_b=0.543$, simultaneously for perturbations of arbitrary wavelength. However, experimental and numerical evidence shows that the free surface of a uniaxially compressed body becomes unstable for larger stretches, approximately at $\lambda=0.645$ \citep{trujillo2008creasing, hong2009formation, wong2010surface, hohlfeld2011unfolding}.
Moreover, the free surface does not exhibit wrinkles, as suggested by the incremental theory, but instead a localised crease with self-contact.

Similar crease-like instabilities have also been observed in a variety of deformations and materials, see for example \citep{willis1948instability,tanaka1987mechanical,gent1999surface, hohlfeld2011unfolding,tallinen2013surface,tallinen2016growth,ben2025wrinkles, springhetti2026tensile}.

The mathematical characterisation of the onset of this phenomenon is still an open problem. A similar creasing instability in compressible swollen gels was studied by \citet{onuki1989theory}, who found that folds form only beyond a linear instability threshold that generalises Biot's criterion to compressible media.

Several works have investigated creasing by introducing a regularisation at the free surface, such as a surface energy or an elastic coating, thereby introducing a characteristic length into the problem \citep{amar2010swelling,hohlfeld2011unfolding,chen2012surface}. Other works have investigated the formation of creases through the subcritical post-buckling behaviour of wrinkling modes and their sensitivity to imperfections \citep{cao2012wrinkles,fu2015buckling}. More recently, \citet{pandurangi2022nucleation} obtained localised equilibrium configurations in homogeneous elastic media by following bifurcating branches in bilayer systems and subsequently removing the stiffness contrast between the film and the substrate.

The onset of creasing has also been investigated through energetic arguments. In particular, \citet{hong2009formation} have numerically identified the critical stretch by comparing the elastic energy of a creased configuration with that of the homogeneous state, exploiting finite element simulations. The scale-free nature of the instability and the distinction between the thresholds for linear and nonlinear stability were further investigated by \citet{hohlfeld2011unfolding}.

A different approach considers creasing as a genuinely nonlinear instability, in which the displacements can be arbitrarily small while the perturbation of the deformation gradient remains locally finite. As a consequence, the onset of creasing cannot be captured by classical linearisation procedures. In this respect,  \cite{ciarletta2018matched} constructed an approximate solution describing a crease by means of matched asymptotic expansions, identifying the loss of marginal stability of the inner solution as a necessary condition for crease nucleation. The resulting threshold is close to those previously obtained in experiments and numerical simulations. In a subsequent work,
\cite{ciarletta2019soft} relied on this asymptotic solution to derive an energetic criterion for crease nucleation, based on the vanishing of the driving force associated with an increase in the depth of the furrow. This criterion yields a critical stretch slightly lower than that obtained by \citet{ciarletta2018matched}.
In this work, we analyse the loss of nonlinear stability using a different technique. \cite{ball1984quasiconvexity} established a necessary condition for a stationary point of an elastic energy functional to be a strong local minimiser based on a condition, known as quasiconvexity at the boundary (QCB in the following). Such a condition has been extended to incompressible media by
\cite{mac2005necessary} and  has already been used to characterise the onset of other nonlinear instabilities as a sufficient condition, see for instance \cite{ball2016quasiconvexity}.
Several authors have recognised the possible role of QCB in the creasing instability, see for example \citep{coman2008asymptotic, hohlfeld2011unfolding,ciarletta2019soft}. However, the precise characterisation of QCB for this problem has not yet been proposed.
Indeed, establishing this connection within the rigorous framework of incompressible elasticity poses additional mathematical difficulties. In particular, crease-like deformations are generally not sufficiently regular to serve directly as test functions in the theorem of \cite{mac2005necessary}. As pointed out by \cite{cawte2020surface}, extending this theorem to Lipschitz perturbations remains an open problem. Here, we circumvent this difficulty by explicitly constructing smooth approximations of crease-like perturbations that preserve incompressibility and global injectivity, while ensuring convergence of the elastic energy.

In the present manuscript, we investigate quasiconvexity at the boundary and test it against perturbations that closely resemble an incipient crease.
The paper is organised as follows. In Section \ref{sec:2}, we introduce the basic definitions and notation for the problem. In Section \ref{sec:construction} we present the construction of the incompressible crease-like perturbation. In Section \ref{sec:numerical-implementation}, we describe the numerical procedure used to obtain an optimised perturbation that minimises the elastic energy.
Finally, in Section \ref{sec:conclusioni} we summarize the main results and discuss possible directions for future research.

\section{Problem formulation and background on quasiconvexity at the boundary}
\label{sec:2}
Let us consider a body with reference configuration $\Omega_r\subset\mathbb{R}^2$,
where $\Omega_r$ is a bounded, open set with smooth boundary. We denote by $\vect{X}=(X,Y)\in\Omega_r$ a material point.
Let $\vect{\chi}:\Omega_r\rightarrow \mathbb{R}^2$ be the deformation field and let  $\vect{x}$ denote the current position vector, with $\vect{x}=\vect{\chi}(\vect{X})$. The deformation gradient is $\tens{F} = \nabla\vect{\chi}$.

In what follows, we assume that the material is incompressible and hyperelastic, so that the deformation is subject to the constraint $\det\tens{F} = 1$.
The strain energy density is therefore a function $W:\Omega_r  \times SL(2)\to\mathbb{R}$, where $SL(2)$ is the special linear group in $\mathbb{R}^2$. Therefore, the energy functional is defined as
\begin{equation}
    \label{eq:energy_func}
    \mathcal{E}[\vect{\chi}] = \int_{\Omega_r}W(\vect{X},\nabla \vect{\chi}(\vect{X}))\,\mathrm{d}\vect{X}.
\end{equation}

Hereafter, we assume that $\vect{\chi}$ belongs to the functional space
\[
    \mathcal{A} = \{\vect{\chi}\in C^{1,\alpha}(\overline{\Omega}_r,\mathbb{R}^2): \vect{\chi}=\vect{\chi}_D\text{ on }\Gamma_D, \vect{\chi}\text{ is injective},\text{ and }\det\nabla\vect \chi = 1\}.
\]
Here, $C^{1,\alpha}(\overline{\Omega}_r,\mathbb{R}^2)$ is the space of H\"older continuously differentiable functions from $\Omega_r$ into  $\mathbb{R}^2$, with $0<\alpha<1$, and $\Gamma_D$ is a subset of $\partial \Omega_r$ over which the deformation $\vect{\chi}_D:\Gamma_D\rightarrow \mathbb{R}^2$ is imposed. On the remaining part of the body's boundary $\Gamma_N$, we assume that no traction is applied. Specifically, $\partial\Omega_r = \Gamma_D\cup\Gamma_N$ and $\Gamma_D\cap\Gamma_N$ has zero measure. We denote by $\|\cdot\|_{C^{m,\alpha}(\overline{\Omega}_r,\mathbb{R}^2)}$ the H\"older norm of the space $C^{m,\alpha}(\overline{\Omega}_r,\mathbb{R}^2)$. We will omit the sets when they are clear from the context.

It is well known that equilibrium solutions of this mechanical problem correspond to the stationary points of the energy functional \eqref{eq:energy_func}. Stability, on the other hand, is often investigated by checking if a stationary point is a local minimiser of the energy in a suitable topology. In what follows, we adopt the following characterisation:
\begin{itemize}
    \item a function $\vect{\chi}\in \mathcal{A}$ is a weak local minimiser of $\mathcal{E}$ if there exists $\varepsilon>0$ such that $\mathcal{E}[\vect{\chi}]\leq\mathcal{E}[\vect{\varphi}]$ for all the functions $\vect{\varphi}\in\mathcal{A}$ such that $\|\vect{\chi}-\vect{\varphi}\|_{C^{1,\alpha}}<\varepsilon$.
    \item a function $\vect{\chi}\in \mathcal{A}$ is a strong local minimiser of $\mathcal{E}$ if there exists $\varepsilon>0$ such that $\mathcal{E}[\vect{\chi}]\leq\mathcal{E}[\vect{\varphi}]$ for all the functions $\vect{\varphi}\in\mathcal{A}$ such that $\|\vect{\chi}-\vect{\varphi}\|_{C^{0,\alpha}}<\varepsilon$.
\end{itemize}

We now state a modified version of a theorem by \cite{mac2005necessary} in the formulation proposed by \cite{cawte2020surface}. 	This result extends the theorem by \cite{ball1984quasiconvexity} to incompressible media.

We take a point $\vect{X}_0\in \Gamma_N$, with outward unit normal $\vect{N}$. We introduce the half-plane
\begin{equation}
    \label{eq:HN}
    H_{\vect{N}}=\{\vect{X}\in \mathbb{R}^2: \vect{X}\cdot\vect{N}\leq0\}.
\end{equation}

\begin{theorem}
    \label{thm:ilteorema}

    We consider a bounded neighbourhood $U\subset\mathbb{R}^2$ of the origin. Let us set $\tens{F}_0 = \nabla\vect{\chi}(\vect{X}_0)$.
    If $\vect{\chi}$ is a strong local minimiser of $\mathcal{E}$, then
    \begin{equation}
        \label{eq:quasiconviexity_boundary}
        \Delta\mathcal{E}[\vect{\varphi};U]\coloneqq\int_{U\cap H_{\vect{N}}}\left[W(\vect{X}_0,\nabla\vect{\varphi}(\vect{X}))- W(\vect{X}_0,\tens{F}_0)\right]\,\mathrm{d}\vect{X}\geq0
    \end{equation}
    for all the smooth, injective functions $\vect{\varphi}:U\cap H_{\vect{N}}\rightarrow \mathbb{R}^2$ such that $\det\nabla\vect{\varphi}=1$ and $\vect{\varphi}(\vect{X}) = \tens{F}_0\vect{X}$ in a neighbourhood of $\partial U\cap H_{\vect{N}}$.
\end{theorem}

\begin{figure}[b!]
    \centering
    \includegraphics[width=0.5\textwidth]{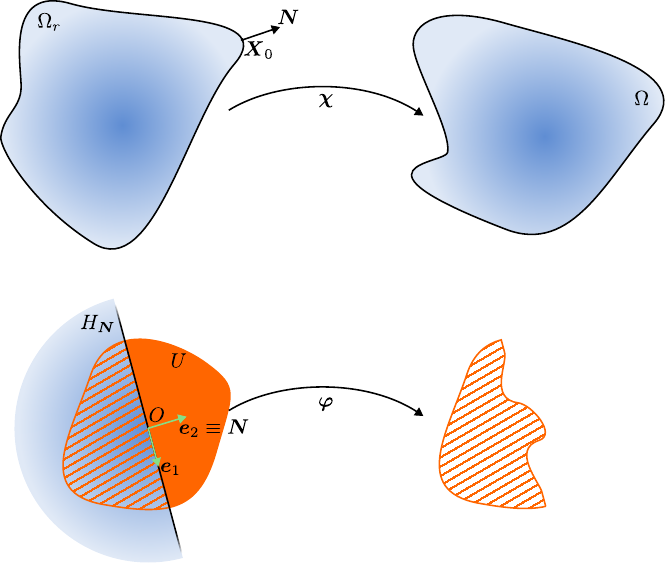}
    \caption{Representation of the construction involved in Theorem~\ref{thm:ilteorema}. The top part represents the deformation $\vect{\chi}$, a stationary point of the energy functional, and the bottom part the localised deformation of the portion of the neighbourhood $U$ of the origin contained in the half-plane $H_{\vect{N}}$.}
    \label{fig:domini}
\end{figure}

In Figure \ref{fig:domini} we illustrate the construction of Theorem \ref{thm:ilteorema}.
The condition \eqref{eq:quasiconviexity_boundary} is known as quasiconvexity at the boundary (QCB). Note that it is independent of the chosen neighbourhood $U$. Indeed, we take $0<\rho<1$ and we consider the following rescaling
\[
    \bm{\varphi}_\rho(\boldsymbol{X})=\begin{cases}
        \rho \,\bm{\varphi}\left(\frac{\boldsymbol{X}}{\rho}\right)\quad & \text{if $\boldsymbol{X}\in \rho \,U\cap H_{\vect{N}}$},      \\
        \tens{F}_0 \vect{X}\quad                                         & \text{if $\boldsymbol{X}\in H_{\vect{N}}\setminus \rho\, U$}.
    \end{cases}
\]
We obtain
$$
    \Delta \mathcal{E}[\bm{\varphi}_\rho;\rho\, U]=\rho^2 \Delta \mathcal{E}[\bm{\varphi};U]
$$
and therefore, we can arbitrarily shrink the neighbourhood $U$ without changing the sign of $\Delta\mathcal{E}$.
Moreover, we observe that
$$
    \|\bm{\varphi}_\rho-\tens F_0 \vect{X}\|_{C^{0,\alpha}(\rho\, \overline{U}\cap H_{\vect{N}},\mathbb{R}^2)}\leq\rho^{1-\alpha}\|\bm{\varphi}-\tens F_0 \vect{X}\|_{C^{0,\alpha}(\overline{U}\cap H_{\vect{N}},\mathbb{R}^2)}\to 0 \qquad \text{as } \rho \to 0.
$$
Thus, as $\rho\to 0$ the field $\vect{\varphi}_\rho$ is an incompressible deformation arbitrarily close to $\tens F_0 \vect{X}$ in the $C^{0,\alpha}$ topology.  As a consequence, if $\Delta\mathcal{E}[\vect{\varphi};U]$ is strictly negative for some admissible $\vect{\varphi}$, $\tens{F}_0\vect{X}$ cannot be a strong local minimiser on $U\cap H_{\vect{N}}$.

More explicitly, violation of QCB provides a sufficient criterion to establish that a stationary point is no longer a strong local minimiser and localisation phenomena can occur.

The construction with the homogeneously deformed half-plane in Theorem~\ref{thm:ilteorema} is reminiscent of the seminal work of \cite{biot1963surface}, where the linear stability of a compressed half-space is studied by the theory of incremental deformations. Within this theory, perturbations are  small in the $C^{1,\alpha}$ norm. If QCB is violated, then the homogeneously compressed half-plane is not a strong local minimiser. Hereafter, we will show that this happens at smaller compressive strains than those predicted by Biot’s criterion ($\lambda\simeq0.543$).

To this end, we assume
\[
    \tens{F}_0 = \lambda\vect{e}_1\otimes\vect{e}_1+\lambda^{-1}\vect{e}_2\otimes\vect{e}_2,\quad 0<\lambda<1,
\]
where $(\vect{e}_1,\vect{e}_2)$ is an orthonormal  basis, with $\vect{e}_2=\vect{N}$. In particular $\vect{X} = X_1\vect{e}_1+X_2\vect{e}_2$. We remark that, from \eqref{eq:HN}, we have $X_2\le 0$ for a point belonging to $H_{\vect{N}}$.

As a constitutive law, we focus on the neo-Hookean energy density, that is
\begin{equation}
    \label{eq:neo-hook}
    W(\vect{X}_0, \tens F)=\frac{\mu}{2}\tr(\tens{F}^T\tens{F}).
\end{equation}
Here, $\mu>0$ is the shear modulus.

We observe that, under these assumptions, if QCB is lost at $\lambda=\lambda^\star$ for a perturbation
\[
    \vect{\varphi}^\star =\varphi^\star_1\vect{e}_1+\varphi^\star_2\vect{e}_2,
\]
then \eqref{eq:quasiconviexity_boundary} does not hold for all $0<\lambda<\lambda^\star$. Let $\tens{F}_0^\star$ be the corresponding deformation gradient. From \eqref{eq:neo-hook}, we can write
\[
    \Delta\mathcal{E}[\vect{\varphi}^\star;U]=\frac{\mu}{2}\Bigg[\overbrace{\int_{U\cap H_{\vect{N}}}\|\nabla\varphi_1^\star\|^2-{\lambda^\star}^2\,\mathrm{d}\vect{X}}^{\eqqcolon A} +\overbrace{\int_{U\cap H_{\vect{N}}}\|\nabla\varphi_2^\star\|^2-{\lambda^\star}^{-2}\,\mathrm{d}\vect{X}}^{\eqqcolon B}\Bigg]<0.
\]
By introducing $\vect{v}(\vect{X}) = \vect{\varphi}^\star(\vect{X}) -\tens{F}_0^\star\vect{X}$, we have
\[
    \|\nabla\varphi_1^\star\|^2 = {\lambda^\star}^2 + 2 \lambda^\star \partial_{X_1}v_1+\|\nabla v_1\|^2,
\]
and therefore
\[
    A = \int_{U\cap H_{\vect{N}}}2 \lambda^\star \partial_{X_1}v_1+\|\nabla v_1\|^2\,\mathrm{d}\vect{X}=\int_{U\cap H_{\vect{N}}}\|\nabla v_1\|^2\,\mathrm{d}\vect{X}\geq 0,
\]
where the first addend vanishes by the divergence theorem. Thus, we must have $B<-A\leq0$. Now, if $0<\lambda<\lambda^\star$, we can take
\[
    \vect{\varphi} = \tens{F}_0(\tens{F}_0^\star)^{-1}\vect{\varphi}^\star.
\]
Such a perturbation satisfies all the hypotheses of Theorem~\ref{thm:ilteorema}, and
\[
    \begin{aligned}
        \Delta\mathcal{E}[\vect \varphi;U] & = \frac{\mu}{2}\int_{U\cap H_{\vect N}} \left(\frac{\lambda}{\lambda^\star}\right)^2 \|\nabla\varphi_1^\star\|^2-\lambda^2+ \left(\frac{\lambda^\star}{\lambda}\right)^2 \|\nabla\varphi_2^\star\|^2-\lambda^{-2}\,\mathrm{d}\vect{X}= \\
                                           & =\frac{\mu}{2}\left(\left(\frac{\lambda}{\lambda^\star}\right)^2 A+ \left(\frac{\lambda^\star}{\lambda}\right)^2 B \right).
    \end{aligned}
\]
Since $\lambda^\star\lambda^{-1}>1$, then $\Delta\mathcal{E}[\vect \varphi;U]<\Delta\mathcal{E}[\vect \varphi^\star;U]<0$ and thus QCB is lost.

In the following Sections, we proceed by constructing explicitly the admissible incompressible injective perturbation with negative $\Delta \mathcal{E}[\bm{\varphi}; U]$.

The idea is to first construct a less regular perturbation $\vect{\varphi}$ that makes $\Delta\mathcal{E}$ negative. Then, we show that there exists a sequence of $C^{\infty}$ functions that converges to $\vect{\varphi}$ while preserving global injectivity, incompressibility and the negative sign of $\Delta\mathcal{E}$.

\section{Construction of the perturbation}
\label{sec:construction}
In what follows, $B(\vect{0},R)$ denotes the open ball centred at the origin $\vect{0}$ and with radius $R$. The closure of a set $A$ is indicated with $\overline{A}$.

We take the neighbourhood
\[
    U = \overline{B(\vect{0},R_o)}= \{\vect{X}\in\mathbb{R}^2\;:\; X_1^2+X_2^2\le R_o^2\}.
\]
In particular we get
\begin{equation}
    \label{eq:en_F0}
    \int_{U\cap H_{\vect{N}}} W(\vect{X}_0,\tens{F}_0)\,\mathrm{d}\vect{X} = \int_{U\cap H_{\vect{N}}}\frac{\mu}{2}\left(\lambda^2 + \frac{1}{\lambda^2}\right)\,\mathrm{d}\vect{X}.
\end{equation}

We introduce material polar coordinates denoted by $(R,\Theta)$ and
the reference frame is denoted by $(\boldsymbol{e}_R,\boldsymbol{e}_\Theta)$
with
$$
    \boldsymbol{e}_R(\Theta)=\sin \Theta \boldsymbol{e}_1-\cos \Theta\boldsymbol{e}_2,\quad \boldsymbol{e}_\Theta(\Theta)=\cos \Theta \boldsymbol{e}_1+\sin \Theta\boldsymbol{e}_2.
$$
Since $U$ is a neighbourhood of the origin, and we have to work in $U\cap H_{\vect{N}}$, we can write
$$
    \boldsymbol{X}=R\boldsymbol{e}_R(\Theta), \quad \text{with}\quad \Theta\in\left[-\frac{\pi}{2},\frac{\pi}{2}\right].
$$
We set $\vect{y} = y_1 \vect{e}_1 + y_2\vect{e}_2 = \vect{\varphi}(\vect{X})$.

Inspired by \cite{ciarletta2018matched}, we propose a class of perturbations composed of two parts: a core that reproduces the tip of the crease and a transition zone joining the cusp to the deformation outside $U$, hereafter referred to as the base state.
\subsection{Compressed folding core}
We make use of the controllable deformation proposed by \cite{singh1965note}, which  describes the folding of a half-plane about a point. \cite{ciarletta2018matched} uses this deformation to describe the core of the crease through a matched asymptotic expansion. Remarkably, he finds that the original deformation of \cite{singh1965note} does not allow us to complete the matching and the inner solution must undergo an instability. In particular, the resulting deformation resembles a uniaxial stretch of the closed half-plane in the direction tangent to the material free surface.

Motivated by these observations, we introduce $0<R_i<R_o$. In the perturbed configuration, we use the current polar frame $(\vect{e}_r,\vect{e}_\theta)$ centred at $\vect{\varphi}(\vect{0})=-h\vect{e}_2$, where $h>0$ is the downward displacement of the tip. In particular,
\begin{equation}
    \label{eq:eretheta}
    \boldsymbol{e}_r(\theta)=\sin \theta \boldsymbol{e}_1-\cos \theta\boldsymbol{e}_2,\quad \boldsymbol{e}_\theta(\theta)=\cos \theta \boldsymbol{e}_1+\sin \theta\boldsymbol{e}_2.
\end{equation}

For $R\in[0,R_i]$, we define the profile of the core as
\begin{equation}
    \label{eq:phicore}
    \bm{\varphi}_\text{core}(\vect{X})=-h\boldsymbol{e}_2+\tens A_\alpha
    \frac{R}{\sqrt{\kappa}}\boldsymbol{e}_r(\kappa\Theta),\quad \text{with}\quad \tens A_{\alpha}=\alpha \boldsymbol{e}_1\otimes \boldsymbol{e}_1+\frac{1}{\alpha}\boldsymbol{e}_2\otimes \boldsymbol{e}_2,
\end{equation}
where $\kappa\in\lbrack 1,2)$, $\alpha>0$, and $\tens A_\alpha$ describes an isochoric axial deformation. The parameter $\kappa$ describes the angular closure of the fold; in particular, in the limit $\kappa\to2$ one obtains the fully folded half-plane. Setting $\alpha=1$ allows us to recover the \cite{singh1965note} deformation, while $\alpha<1$ introduces an isochoric compression in the $\vect{e}_1$ direction.

From \eqref{eq:phicore}, the gradient of $\vect{\varphi}_\text{core}$ reads
\[
    \nabla\bm{\varphi}_\text{core}
    =\tens A_\alpha\left(\frac{1}{\sqrt{\kappa}} \boldsymbol{e}_r(\kappa\Theta)\otimes \boldsymbol{e}_R(\Theta)+\sqrt{\kappa}\boldsymbol{e}_\theta(\kappa\Theta)\otimes \boldsymbol{e}_\Theta(\Theta)\right).
\]
We observe that $\bm{\varphi}_\text{core}$ is injective since $\kappa<2$.

Note that  $\theta\neq \kappa \Theta$. Let $\psi=\kappa\Theta$. Then we have
$$
    \bm{\varphi}_\text{core}+h\boldsymbol{e}_2=
    \frac{R\alpha}{\sqrt{\kappa}}\sin \psi  \boldsymbol{e}_1-\frac{R}{\alpha\sqrt{\kappa}}\cos \psi \boldsymbol{e}_2 .
$$
We have $\vect{y}+h\boldsymbol{e}_2=\bm{\varphi}_{\text{core}}+h\boldsymbol{e}_2 = r \sin \theta\vect{e}_1 - r\cos \theta\vect{e}_2$, so that
$$
    r\sin \theta=\frac{R\alpha}{\sqrt{\kappa}}\sin \psi,\quad r\cos\theta=\frac{R}{\alpha\sqrt{\kappa}}\cos \psi, \quad \text{with}\quad \tan \theta=
    \alpha^2\tan \psi.
$$
It is convenient now to define the maps
\begin{equation}
    \label{eq:PhiXi}
    \Phi(\theta; \alpha,\kappa):=\frac{\alpha^2}{\kappa(\alpha^4\cos^2\theta+\sin^2\theta)}, \quad \Xi(\theta;\alpha,\kappa):=\int_0^\theta \Phi(\xi;\alpha,\kappa)\,\mathrm{d}\xi.
\end{equation}
Therefore, we can write\footnote{We do not use $\arctan$ for $\Xi$ since $\theta\in[-\pi,\pi]$.}
\begin{equation}
    \label{eq:ThetaXi}
    \psi=\Xi(\theta;\alpha,1),\quad
    \Theta=\frac{\psi}{\kappa}=\Xi(\theta;\alpha,\kappa).
\end{equation}
We also have
\begin{equation}
    \label{eq:rPhi}
    r=R\sqrt{\Phi(\theta;\alpha,\kappa)}.
\end{equation}
Thus, we have obtained the maps connecting the reference and the current coordinates.

The points belonging to the deformed free surface of the half-plane are described by reference points for which $\Theta=\pm\pi/2$, i.e. $\psi=\pm \kappa\pi/2$, so that, in the current configuration, $\theta\in [-\theta_M,\theta_M]$, with
\[
    \theta_{M}=\Xi^{-1}\left(\frac{\pi}{2};\alpha,\kappa\right).
\]
Therefore, the free boundary corresponds to points with $\theta=\pm \theta_{M}$.

We now compute 	the energy associated with this perturbation of the core. Since $\bm{\varphi}_{\text{core}}$ is defined on the reference configuration, we get
\[
    \|\nabla\bm{\varphi}_{\text{core}}\|^2 =\frac{1}{\kappa}\alpha^2\sin^2(\kappa\Theta)+\frac{1}{\kappa\alpha^2}\cos^2(\kappa\Theta)+\kappa\alpha^2\cos^2(\kappa\Theta)+\frac{\kappa}{\alpha^2}\sin^2(\kappa\Theta)
\]
with $\Theta\in[-\frac{\pi}{2},\frac{\pi}{2}]$. The quantity $\|\nabla\bm{\varphi}_{\text{core}}\|^2$ is bounded.
By defining
\begin{gather*}
    \frac{C_\kappa}{\kappa}:=\int_{-\frac{\pi}{2}}^{\frac{\pi}{2}} \cos^2(\kappa\Theta)\,\mathrm{d}\Theta=\frac{\pi}{2}+\frac{\sin(\kappa\pi)}{2\kappa},
    \qquad
    \frac{S_\kappa}{\kappa}:=\int_{-\frac{\pi}{2}}^{\frac{\pi}{2}} \sin^2(\kappa\Theta)\,\mathrm{d}\Theta=\frac{\pi}{2}-\frac{\sin(\kappa\pi)}{2\kappa},\\
    I_\kappa(\alpha)=\int_{-\frac{\pi}{2}}^{\frac{\pi}{2}}\|\nabla\bm{\varphi}_{\text{core}}\|^2\,\mathrm{d}\Theta=\alpha^2\left(C_\kappa+\frac{S_\kappa}{\kappa^2}\right)+\frac{1}{\alpha^2}\left(S_\kappa+\frac{C_\kappa}{\kappa^2}\right),
\end{gather*}
after some algebra, we obtain
\begin{equation}
    \label{eq:DeltaE_core}
    \Delta\mathcal{E}[\bm{\varphi}_\text{core}; B(\vect{0},R_i)]=\frac{\mu R_i^2}{4}
    \left[I_\kappa(\alpha)
        -\pi\left(\lambda^2+\frac{1}{\lambda^2}\right)\right].
\end{equation}

\begin{rem}
    We can use the functions $\Xi$ and $\Phi$ to describe the base state as well. For the base state in $R\ge R_o$, we use polar coordinates centred at the origin, so that $\tens F_0 \boldsymbol{X}=r \boldsymbol{e}_r(\theta)$.	Following the same procedure, we have
    \begin{equation}
        \label{eq:inv_base_rt}
        r=R\sqrt{\Phi(\theta;\lambda,1)},\qquad
        \Theta=\Xi(\theta;\lambda,1)=\arctan\left(\frac{\tan \theta}{\lambda^2}\right).
    \end{equation}
    Thus, the core and the base deformation have the same structure, with the reference angle being expressed as a function of the current angle. The free boundary $\Theta=\pm \pi/2$ corresponds to $\theta=\pm\pi/2$ in the homogeneous state.
\end{rem}
\begin{rem}
    \label{rem:alpha}
    We notice that, once $\lambda$ is fixed, the energy contribution \eqref{eq:DeltaE_core} is minimised by the value
    $$\overline{\alpha}=\sqrt[4]{\frac{\pi  \kappa ^3-\kappa ^2 \sin (\pi  \kappa )+\pi  \kappa +\sin (\pi  \kappa )}{\pi  \kappa ^3+\kappa ^2 \sin (\pi  \kappa )+\pi  \kappa -\sin (\pi  \kappa )}},$$
    which, for $\kappa\in\lbrack 1,2)$, varies  in the interval $[1,1.04283]$, with $\overline{\alpha}\to 1$ when $\kappa\to 2$.

    This, however, raises a question. Why do we need to introduce $\alpha$ if this locally increases the elastic energy, especially in the limit $\kappa\to2$? By adding a compression along the $\vect{e}_1$ direction, the material in $R>R_i$ can potentially release the axial compression $\lambda$, leading to a lower total energy.
    This is also supported  by the theoretical results of \cite{ciarletta2018matched}, where the axial compression of the core is crucial to construct an approximate crease.
\end{rem}
We now construct the perturbation in the transition zone between the core and the base state.

\subsection{Interpolation between the crease core and the base state}
\label{sec:matcher}
We introduce the auxiliary variable  $t\in [0,T]$, with $t=\ln(R/R_i)$ and $T = \ln(R_o/R_i)$. Then, $R(t)=R_ie^t$, and $R$ varies in $[R_i,R_o]$.
We observe that the current frames in the core and the base state have different origins. Therefore, we use a current frame for the transition zone whose origin depends on $t$. Specifically, we take $\vect{o}(t)=-d(t)\boldsymbol{e}_2$, where $d\in C^\infty([0,T])$, with $d(0)=h$ and $d(T)=0$.

Analogously to \eqref{eq:ThetaXi}, \eqref{eq:rPhi} and \eqref{eq:inv_base_rt}, we can write
\begin{equation}
    \label{eq:Hq}
    \Theta=H(t,\theta),\quad \text{and}\quad r=R(t)\sqrt{q(t,\theta)}.
\end{equation}
The perturbation in this transition zone is taken as
\begin{equation}
    \label{eq:phitz}
    \bm{\varphi}_\text{tz}(\vect{X})=\widehat{\bm{\varphi}}_\text{tz}(t,\theta)=-d(t)\boldsymbol{e}_2+r(t,\theta)\boldsymbol{e}_r(\theta)=-d(t)\boldsymbol{e}_2+R(t)\sqrt{q(t,\theta)}\boldsymbol{e}_r(\theta)
\end{equation}
where $\vect{e}_r$ and $\vect{e}_\theta$ are defined as in \eqref{eq:eretheta}.

\begin{rem}
    \label{rem:invert}
    We require the derivative $\partial_\theta H$ to be strictly positive, so that $H$ can be inverted to obtain $\theta$ as a function of $t$ and $\Theta$. Therefore, for each $t$ and $\theta$, there exists a unique associated $\Theta$.
\end{rem}

We assume $q(t,\theta)$ to be of the form
\begin{equation}
    \label{eq:q}
    q(t,\theta)=\beta(t)\Phi(\theta;\lambda,1) + (1-\beta(t))\Phi(\theta;\alpha,\kappa)+c(t)\cos(2\theta),
\end{equation}
where $\beta$ and $c$ are functions in $C^\infty([0,T])$.
The first two terms interpolate the core and the base state, while the last term allows for relaxation of the axial compression in the $\vect{e}_1$ direction, see Remark \ref{rem:alpha}.

The map $H(t,\theta)$ can be written as a function of $q$ and $d$ through the incompressibility constraint
\begin{equation}
    \label{eq:incompressibiliphitz}
    \det \nabla\bm{\varphi}_\text{tz}=1.
\end{equation}
Introducing $\vect{\xi} = (t,\theta)$, from \eqref{eq:phitz}, we can write
\begin{equation}
    \label{eq:nablaphitz}
    \nabla\vect{\varphi}_\text{tz} = \nabla_{\vect{\xi}}\widehat{\vect{\varphi}}_{\text{tz}}\nabla\vect{\xi},
\end{equation}
and combining \eqref{eq:incompressibiliphitz} and \eqref{eq:nablaphitz} we obtain
\begin{equation}
    \label{eq:detdivision}
    \det \nabla\bm{\varphi}_\text{tz}=\frac{\det(\nabla_{\vect{\xi}}\widehat{\bm{\varphi}}_\text{tz})}{\det(\nabla_{\vect{\xi}}\boldsymbol{X})}=1.
\end{equation}
We have
\[
    \left\{
    \begin{aligned}
         & \partial_t \widehat{\bm{\varphi}}_\text{tz}=-d'(t)\boldsymbol{e}_2+R(t)\left(\sqrt{q(t,\theta)}+\frac{\partial_t q(t,\theta)}{2\sqrt{q(t,\theta)}}\right)\boldsymbol{e}_r(\theta),        \\
         & \partial_\theta \widehat{\bm{\varphi}}_\text{tz}=R(t)\frac{\partial_\theta q(t,\theta)}{2\sqrt{q(t,\theta)}}\boldsymbol{e}_r(\theta)+R(t)\sqrt{q(t,\theta)}\boldsymbol{e}_\theta(\theta).
    \end{aligned}
    \right.
\]
Then the Jacobian is given by
\begin{equation}
    \label{eq:detphi}
    \det \nabla_{\vect{\xi}}\widehat{\bm{\varphi}}_\text{tz}=R^2(t)\left(q(t,\theta)+\frac{\partial_t q(t,\theta)}{2}\right)+d'(t)R(t)\left(\sin \theta\frac{\partial_\theta q(t,\theta)}{2\sqrt{q(t,\theta)}}+\cos \theta\sqrt{q(t,\theta)}\right).
\end{equation}
Moreover, we have
\begin{equation}
    \label{eq:detX}\det(\nabla_{\boldsymbol{\xi}}\boldsymbol{X})=R(t)^2\partial_\theta H(t,\theta)
\end{equation}
since $\boldsymbol{X}=R(t)\boldsymbol{e}_R(\Theta)$. Thus, $\boldsymbol{X}=R(t)\boldsymbol{e}_R(H(t,\theta))$ and
$$
    \partial_t\boldsymbol{X}(t,\theta)=R(t)\boldsymbol{e}_R(H(t,\theta))+R(t)\partial_t H(t,\theta)\boldsymbol{e}_{\Theta}(H(t,\theta)),\quad \partial_\theta\boldsymbol{X}(t,\theta)=R(t)\partial_\theta H(t,\theta)\boldsymbol{e}_\Theta(H(t,\theta)).
$$

Combining \eqref{eq:detdivision}, \eqref{eq:detphi}, and \eqref{eq:detX}, we find that the constraint \eqref{eq:incompressibiliphitz}
becomes
\begin{equation}
    \label{eq:dHdtheta}
    \partial_\theta H(t,\theta)=q(t,\theta)+\frac{\partial_t q(t,\theta)}{2}+\frac{{d}'(t)}{R(t)}\left(\sin \theta\frac{\partial_\theta q(t,\theta)}{2\sqrt{q(t,\theta)}}+\cos \theta\sqrt{q(t,\theta)}\right).
\end{equation}
To preserve the symmetry of the problem, we can enforce $H(t,0)=0$, i.e. $\theta=0$ if $\Theta=0$. By integrating \eqref{eq:dHdtheta} in $\theta$, we have
\begin{equation}
    \label{eq:Httheta}
    H(t,\theta)=\Xi(\theta;\alpha,\kappa)+b(t)(\Xi(\theta;\lambda,1)-\Xi(\theta;\alpha,\kappa))+\left(\frac{c(t)}{2}+\frac{c'(t)}{4}\right)\sin(2\theta)+\frac{{d}'(t)}{R(t)}\sqrt{q(t,\theta)}\sin \theta,
\end{equation}
where
\begin{equation}
    \label{eq:b}
    b(t)\coloneqq \beta(t)+\frac{1}{2}\beta'(t).
\end{equation}
\begin{rem}
    The function $H$ maps the current angle $\theta$ to the reference one $\Theta$. However, using \eqref{eq:Httheta} and the definitions of $q$ and $\Phi$ (Eqs. \eqref{eq:PhiXi} and \eqref{eq:q}, respectively) we can extend the domain of $H$ to $[0,T]\times[-\pi,\pi]$.
    Clearly, the free boundary is described by points with reference coordinate $\Theta=\pm\pi/2$. In the perturbed configuration, the free surface is described by $\theta=\pm\theta_b(t)$, where $H(t,\theta_b(t))=\pi/2$.
\end{rem}

\begin{rem}
    The choice of working with $(t,\theta)$ instead of $(t,\Theta)$ is motivated by \eqref{eq:incompressibiliphitz}. Indeed, this choice reduces the incompressibility constraint to an integrable first-order equation for $\partial_\theta H(t,\theta)$. Working with the reference coordinates $(t,\Theta)$ would instead lead to a partial differential equation that is more difficult to treat analytically. Mixed reference and current coordinates are frequently used to construct isochoric deformations, see for instance \citep{carroll2004representation,lomeli2009,ciarletta2011generating}.
\end{rem}
Since this profile must match the core for $R\le R_i$ and the base state for $R\ge R_o$ ($t=T$), we prescribe the following boundary conditions
\begin{equation}
    \label{eq:BC}
    \begin{gathered}
        \beta(0)=\beta'(0)=\beta''(0)=\beta'(T)=\beta''(T)=0,\qquad\beta(T)=1, \\
        c(0)=c'(0)=c''(0)=c(T)=c'(T)=c''(T)=0,\\
        {d}'(0)={d}''(0)={d}(T)={d}'(T)={d}''(T)=0,\qquad {d}(0)=h.
    \end{gathered}
\end{equation}
We also have at the two interfaces
$$
    (q,H)=\begin{cases}
        (\Phi(\theta;\alpha,\kappa),\Xi(\theta;\alpha,\kappa)) \quad & t=0, \\
        (\Phi(\theta;\lambda,1),\Xi(\theta;\lambda,1))\quad          & t=T.
    \end{cases}
$$
We require that the fields introduced above satisfy the following constraints
\begin{equation}
    \label{eq:constraints}
    \begin{cases}
        q(t,\theta)>0                 \\
        \partial_\theta H(t,\theta)>0 \\
        b(t)>0
    \end{cases}
    \qquad\text{for }t\in (0,T)\text{ and }\theta\in[-\pi,\pi].
\end{equation}
Owing to the first condition, $\sqrt{q(t,\theta)}$ in \eqref{eq:Hq} is well-defined. The second inequality guarantees the invertibility with respect to the variable $\theta$, as discussed in Remark \ref{rem:invert}.
The third inequality is related to the identification of the free boundary. In order to have $\theta_b<\pi$, in view of the second constraint, we require $H(t,\pi) - \pi/2>0$. Such a condition ensures that the free boundary does not cross the $X_2$ axis, preventing self-intersections. Evaluating \eqref{eq:Httheta} at $\theta=\pi$ gives
\begin{equation}
    \label{eq:H-pi2}
    H(t,\pi)-\frac{\pi}{2}
    =\frac{\pi}{\kappa}-\frac{\pi}{2}
    +\pi\left(1-\frac{1}{\kappa}\right)b(t).
\end{equation}
The smallest value of \eqref{eq:H-pi2} occurs where $b$ attains its minimum. This condition is satisfied whenever $b>0$. We observe that this is a sufficient condition to ensure that \eqref{eq:H-pi2} is positive.

We can now compute the energy variation in the transition zone. As a preliminary step, we can invert $H(t,\theta)$ with respect to $\theta$, obtaining
\begin{equation}
    \label{eq:deftheta}
    \theta = f(t,\Theta)\quad\Rightarrow\quad H(t,f(t,\Theta))=\Theta.
\end{equation}
By differentiating this relation with respect to $t$, we get
\begin{equation}
    \label{eq:diff_H_t_theta}
    \partial_t H + \partial_\theta H\partial_t f = 0\quad\Rightarrow\quad \partial_t f = -\frac{\partial_t H}{\partial_\theta H}.
\end{equation}
Thus, we get
\[
    \begin{aligned}
        \nabla \bm{\varphi}_\text{tz} & =\partial _R\bm{\varphi}_\text{tz}\otimes \boldsymbol{e}_R(\Theta)+\frac{1}{R(t)}\partial_\Theta\bm{\varphi}_\text{tz}\otimes \boldsymbol{e}_\Theta(\Theta)=                                                                                                                                                                  \\
                                      & =\frac{1}{R(t)}\left(\partial_t \widehat{\bm{\varphi}}_\text{tz}-\frac{\partial_t H}{\partial_\theta H}\partial_\theta \widehat{\bm{\varphi}}_\text{tz}\right)\otimes \boldsymbol{e}_R(\Theta)+\frac{1}{R(t)}\frac{1}{\partial_\theta H}\partial_\theta\widehat{\bm{\varphi}}_\text{tz}\otimes \boldsymbol{e}_\Theta(\Theta).
    \end{aligned}
\]
We introduce
$$
    \boldsymbol{A}\coloneqq\frac{\partial_t \widehat{\bm{\varphi}}_\text{tz}}{R(t)}
    ,\qquad
    \boldsymbol{B}\coloneqq\frac{\partial_\theta \widehat{\bm{\varphi}}_\text{tz}}{R(t)},
$$
then
\begin{equation}
    \label{eq:transition-gradient}
    \nabla\bm{\varphi}_\text{tz}=\left(\boldsymbol{A}-\frac{\partial_t H}{\partial_\theta H}\boldsymbol{B}\right)\otimes \boldsymbol{e}_R(\Theta)+\frac{\boldsymbol{B}}{\partial_\theta H}\otimes \boldsymbol{e}_\Theta(\Theta),
\end{equation}
and finally
$$
    \|\nabla\bm{\varphi}_\text{tz}\|^2=\left|\boldsymbol{A}-\frac{\partial_t H}{\partial_\theta H}\boldsymbol{B}\right|^2+\left|\frac{\boldsymbol{B}}{\partial_\theta H}\right|^2.
$$
The energy associated with the transition zone is then
\begin{equation}
    \label{eq:DeltaE_tr}
    \begin{aligned}
        \Delta \mathcal{E}[\bm{\varphi}_\text{tz};B(\vect{0},R_o)\setminus B(\vect{0},R_i)] & =\frac{\mu}{2}\int_{0}^{T} \int_{-\theta_b(t)}^{\theta_b(t)}(\|\nabla\bm{\varphi}_\text{tz}\|^2-\|\tens F_0\|^2)\,R^2\partial_\theta H\,\mathrm{d}\theta  \,\mathrm{d}t                                                                                                                                                           \\
                                                                                            & =\frac{\mu R_i^2}{2}\int_{0}^{T} e^{2t}\int_{-\theta_b(t)}^{\theta_b(t)}\left(\left\|\boldsymbol{A}-\frac{\partial_t H}{\partial_\theta H}\boldsymbol{B}\right\|^2+\left\|\frac{\boldsymbol{B}}{\partial_\theta H}\right\|^2-\left(\lambda^2+\frac{1}{\lambda^{2}}\right)\right)\partial_\theta H\,\mathrm{d}\theta\,\mathrm{d}t,
    \end{aligned}
\end{equation}
since $e^{2t}=R^2/R_i^2$.

In summary, the resulting perturbation is
\begin{equation}
    \label{eq:classe}
    \bm{\varphi}(\boldsymbol{X})=\begin{cases}
        \bm{\varphi}_{\text{core}}(\boldsymbol{X})\quad & 0\le R\le R_i, \\
        \bm{\varphi}_\text{tz}(\boldsymbol{X})\quad     & R_i<R<R_o,     \\
        \tens F_0\boldsymbol{X}\quad                    & R\ge R_o,
    \end{cases}
\end{equation}
which is continuous everywhere and continuously differentiable away from the origin.
The energy variation associated with such a perturbation can be computed from \eqref{eq:DeltaE_core} and \eqref{eq:DeltaE_tr} as
\begin{equation}
    \label{eq:DeltaEtotale}
    \Delta\mathcal{E}[\bm{\varphi};B(\vect{0},R_o)]=\Delta\mathcal{E}[\bm{\varphi}_\text{core};B(\vect{0},R_i)]+\Delta\mathcal{E}[\bm{\varphi}_\text{tz};B(\vect{0},R_o)\setminus B(\vect{0},R_i)].
\end{equation}

\begin{rem}
    A perturbation $\vect{\varphi}$ of the form \eqref{eq:classe} does not satisfy the regularity required by Theorem~\ref{thm:ilteorema}. Indeed, $\vect{\varphi}$ should be injective and $C^\infty$. In Appendices \ref{app:iniettività} and \ref{app:regolarizzazione} we show that there exists a sequence of smooth injective functions $\vect{\varphi}_{\varepsilon,\delta}:U\cap H_{\vect{N}}\to\mathbb{R}^2$ satisfying the assumptions of Theorem~\ref{thm:ilteorema} and such that
    \[
        \vect{\varphi}_{\varepsilon,\delta} \rightarrow \vect{\varphi},\qquad \Delta\mathcal{E}[\vect{\varphi}_{\varepsilon,\delta};U] \rightarrow \Delta\mathcal{E}[\vect{\varphi};U],\qquad \text{as }\varepsilon,\delta\to 0.
    \]
\end{rem}

\section{Numerical optimisation of the perturbation}
\label{sec:numerical-implementation}

We numerically optimise the energy within the family of perturbations constructed above. The unknowns are the three profiles $\beta$, $c$, $d$ and the parameters $T$, $h$,
and $\alpha$.

\subsection{Optimisation algorithm}
We denote the dimensionless depth by $\overline h=h/R_i$ and introduce
$u=t/T\in[0,1]$. The unknown functions are parametrised using polynomials, specifically
\begin{equation}
    \begin{aligned}
        \beta(t)         & =S(u)+G(u)P_\beta(2u-1),            \\
        \frac{d(t)}{R_i} & =\overline h[1-S(u)]+G(u)P_d(2u-1), \\
        c(t)             & =G(u)P_c(2u-1),
    \end{aligned}
    \label{eq:num-profiles}
\end{equation}
where
\[
    S(u)=10u^3-15u^4+6u^5,\qquad G(u)=64u^3(1-u)^3,
    \qquad P_\nu(z)=\sum_{j=0}^{N-1}a_{\nu j}z^j,
    \quad \nu=\beta,d,c.
\]
The function $S$ is the polynomial of lowest degree satisfying
\[
    S(1) = 1,\quad S(0)=S'(0)=S''(0)=S'(1)=S''(1)=0.
\]
The polynomial $G$, together with its first two derivatives, vanishes at both $u=0,1$ and is such that $G(1/2)=1$.
Thus, every choice of the polynomial coefficients $a_{\nu j}$ satisfies the prescribed boundary conditions \eqref{eq:BC}.

In the following, we set $N=12$,
so that there are $39$ scalar unknowns to be optimised, i.e.
\begin{equation}
    \label{eq:parametri}
    \boldsymbol a_\beta,\boldsymbol a_d,
    \boldsymbol a_c,\overline h,T,\alpha.
\end{equation}
The parameter domain is
\[
    a_{\beta j},a_{dj},a_{cj}\in\mathbb R,\qquad
    \overline h\geq0,\qquad T>0,\qquad\alpha>0.
\]

Hereafter, we fix $\kappa=1.9999$ and we minimise the quantity
\begin{equation}
    \label{eq:deltaE}
    \Delta E=\frac{\Delta\mathcal{E}[\bm{\varphi};B(\vect{0},R_o)]}{\mu R_o^2}.
\end{equation}
To this end, we employ a sequential least-squares programming (SLSQP) algorithm. Instead of $T$ and $\alpha$, we optimise their logarithms to ensure their positivity. SLSQP uses finite differences with respect to the optimisation variables, a stopping tolerance of $10^{-10}$ and a limit of 250 iterations at each stretch.

The optimisation starts at $\lambda=0.630$ and proceeds in increments of $\Delta\lambda = 0.001$. For the first minimisation we set all polynomial coefficients in \eqref{eq:num-profiles} to zero and take $(\overline h,T,\alpha)=(2,4,0.8)$. For each value of $\lambda$, we retain up to three sets of parameters from the minimisation. These are the initial vector, the final vector returned by SLSQP, and the vector with the lowest energy among the iterates satisfying the constraints used during the minimisation.

We then check each parameter set using refined grids and quadrature rules, as described below, to ensure that the constraints are satisfied and that the integrals converge. Among the admissible sets of parameters, we select the one with the lowest energy after quadrature refinement. The selected parameters are also used as the initial guess for the optimisation for the stretch $\lambda + \Delta \lambda$.

Regarding the discretisation, the geometric constraints and the energy are evaluated on different sets of nodes. During the minimisation algorithm, at each step we sample $q$ and $H_\theta$ on a uniform $1001\times101$ grid in $(u,\theta)\in[0,1]\times[0,\pi]$, imposing a lower bound of $10^{-4}$ on both sampled minima. To impose $b>0$, we write $b=u^2\widetilde b$ and enforce that the minimum of the polynomial $\widetilde b$ be positive. We compute this minimum by evaluating $\widetilde b$ at $u=0,1$ and at its stationary points in $(0,1)$. For each set of parameters, we check that $\overline h\geq0$, $T>0$, and $\alpha>0$. For validation of the selected sets of parameters, we resample the constraints on a $2001\times1001$ grid.

We compute the energy of the core analytically using \eqref{eq:DeltaE_core}. For the transition zone, we use \eqref{eq:DeltaE_tr}. Let $I(t)$ denote the inner integral in the second expression of \eqref{eq:DeltaE_tr}, restricted to $[0,\theta_b(t)]$. By symmetry the integral over $[-\theta_b(t),\theta_b(t)]$ is $2I(t)$. Hence the contribution of the transition zone to $\Delta E$ is approximated by
\[
    \frac{R_i^2}{R_o^2}\int_0^T e^{2t}I(t)\,\mathrm{d}t
    \simeq \frac{R_i^2}{R_o^2}\frac{T}{2}\sum_{i=1}^{n_t}w_i e^{2t_i} I(t_i),
    \qquad t_i=\frac{T}{2}(1+\xi_i),
\]
where $\xi_i$ and $w_i$ are the Gauss--Legendre nodes and weights on $[-1,1]$.
To compute $I(t_i)$, we first determine $\theta_b(t_i)$ by solving $H(t_i,\theta_b(t_i))=\pi/2$ using Newton’s method. We subdivide $[0,\theta_b(t_i)]$ at the multiples of $\pi/2$ lying in its interior. On each resulting subinterval $[\theta_L,\theta_U]$, we apply a Gauss--Legendre rule in $\theta$ where $n_\theta$ is the number of nodes.

To validate a possible perturbation, we increase the number of radial and angular Gauss--Legendre nodes $(n_t,n_\theta)$. We start at $(80,48)$ and we iteratively double both node counts up to a maximum of $(1280,768)$.

Starting at $(320,192)$, we compare the last three energy values $\Delta E_1,\Delta E_2,\Delta E_3$. Their largest pairwise difference must be at most
\[
    \tau=10^{-10}+10^{-6}\max_{j=1,2,3}|\Delta E_j|.
\]
Then, we also compare the energy at the current pair $(n_t,n_\theta)$ with the energies at $(n_t',n_\theta)$ and $(n_t,n_\theta')$, where $(n_t',n_\theta')$ is the preceding pair in the sequence. Each of these two differences must also be at most $\tau$ in absolute value. These comparisons test the effect of changing one node count at a time, since simultaneous changes can offset each other. When all these checks pass, we retain the energy at $(n_t,n_\theta)$.

The optimisation algorithm is implemented in Python using the NumPy and SciPy libraries.

\subsection{Numerical results}
\label{sec:numerical-results}
\subsubsection{Injective perturbation}

\begin{table}[b!]
    \centering
    \renewcommand{\arraystretch}{1.2}
    \begin{tabular}{@{}l@{\qquad}c@{\qquad}c@{\qquad}c@{}}
        \hline
        Perturbation         & $\lambda$ & $\kappa$  & $\Delta E$            \\
        \hline
        Injective            & $0.640$   & $1.9999$  & $-1.270\times10^{-6}$ \\
                             & $0.641$   & $1.9999$  & $+9.242\times10^{-8}$ \\
        With overlap allowed & $0.666$   & $2.76674$ & $-1.716\times10^{-6}$ \\
                             & $0.667$   & $2.76884$ & $+1.520\times10^{-6}$ \\
        \hline
    \end{tabular}
    \caption{Values of $\lambda$, $\kappa$, and $\Delta E$ at the transition when $\Delta E$ changes sign for both the injective and non-injective perturbation.}
    \label{tab:scan-sign-change}
\end{table}

\begin{figure}[!b]
    \centering
    \includegraphics[width=\linewidth]{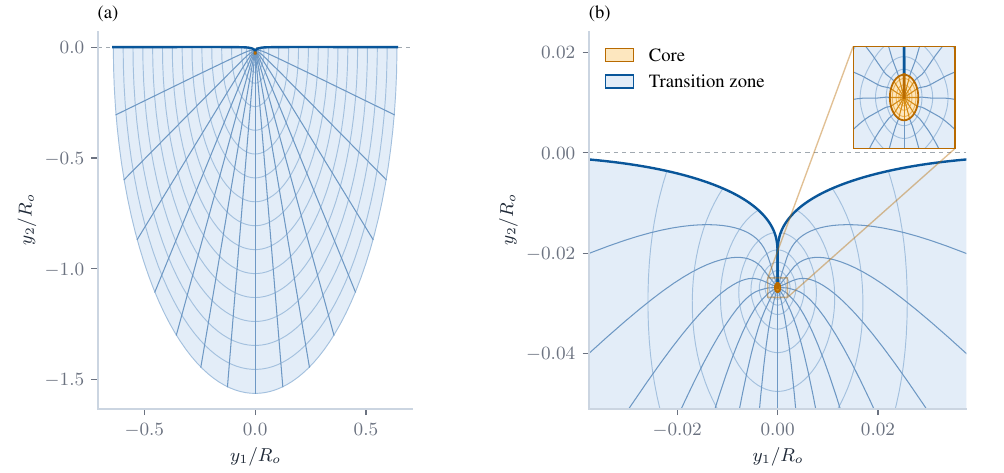}\par\smallskip
    \begin{minipage}[t]{0.75\linewidth}
        \vspace{0pt}
        \centering
        \includegraphics[width=\linewidth]{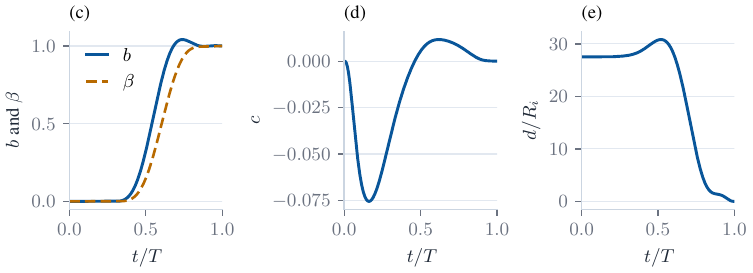}
    \end{minipage}\hfill
    \begin{minipage}[t]{0.225\linewidth}
        \vspace{2bp}
        \raggedright\fontsize{9bp}{11bp}\selectfont
        (f)\par\smallskip
        \renewcommand{\arraystretch}{1.12}
        \begin{tabular}{@{}lr@{}}
            \hline
            Parameter     & Value                 \\
            \hline
            $\lambda$     & $0.640$               \\
            $\kappa$      & $1.9999$              \\
            $\alpha$      & $0.79053$             \\
            $T$           & $6.93160$             \\
            $\overline h$ & $27.51736$            \\
            $R_i/R_o$     & $9.7644\times10^{-4}$ \\
            \hline
        \end{tabular}
    \end{minipage}
    \caption{Injective perturbation at $\lambda=0.640$. Panels (a) and (b) show the perturbed configuration and a detail of the crease tip. The core is shown in orange and the transition zone in blue. Panels (c), (d), and (e) show $b$ and $\beta$, $c$, and $d/R_i$ as functions of $t/T$, respectively. Panel (f) gives the parameters of the perturbation.}
    \label{fig:injective-deformation}
\end{figure}
The largest value of $\lambda$ for which we find a negative $\Delta E$ is $\lambda=0.640$, see Table~\ref{tab:scan-sign-change}.

Figure~\ref{fig:injective-deformation} (a-b) shows 	the deformed configuration, highlighting the core and the transition zone. Near $R=R_i$, the transition zone remains close to the core profile. Indeed, $d$ varies slowly and the values of $b$ and $\beta$ remain small in the first part of the transition zone, see Figure~\ref{fig:injective-deformation} (c-e).

We observe that $\alpha$ is lower than $1$, as reported in the table in Figure~\ref{fig:injective-deformation} (f). As discussed in Remark~\ref{rem:alpha}, this increases the energy of the core but allows energy to be released in the transition zone. We have tested the same minimisation algorithm setting $\alpha=1$ and leaving all the other quantities free. In this case, violation of QCB takes place at much smaller stretches, suggesting that the compression $\alpha$ is of fundamental importance, in agreement with the observations by \cite{ciarletta2018matched}.

\subsubsection{Perturbation with overlap allowed}
\label{sec:noninjective-comparison}

\begin{figure}[t!]
    \centering    \includegraphics[width=\linewidth]{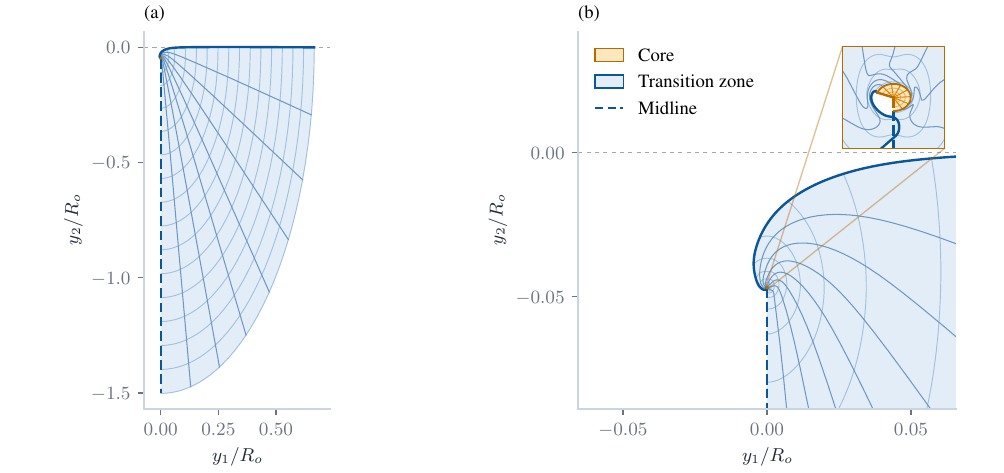}\par\smallskip
    \begin{minipage}[t]{0.75\linewidth}
        \vspace{0pt}
        \centering
        \includegraphics[width=\linewidth]{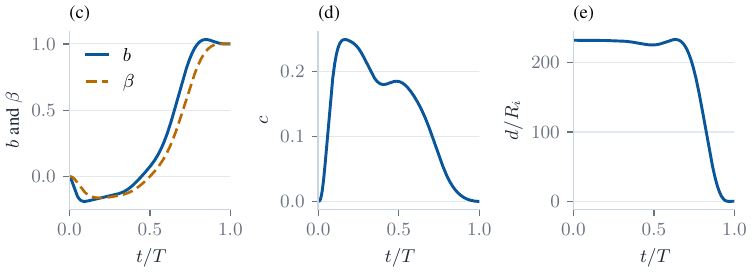}
    \end{minipage}\hfill
    \begin{minipage}[t]{0.225\linewidth}
        \vspace{2bp}
        \raggedright\fontsize{9bp}{11bp}\selectfont
        (f)\par\smallskip
        \renewcommand{\arraystretch}{1.12}
        \begin{tabular}{@{}lr@{}}
            \hline
            Parameter     & Value                 \\
            \hline
            $\lambda$     & $0.666$               \\
            $\kappa$      & $2.76674$             \\
            $\alpha$      & $1.12540$             \\
            $T$           & $8.50963$             \\
            $\overline h$ & $232.34119$           \\
            $R_i/R_o$     & $2.0152\times10^{-4}$ \\
            \hline
        \end{tabular}
    \end{minipage}
    \caption{Perturbation with overlap at $\lambda=0.666$. Panels (a) and (b) show the perturbed configuration of the right half of the domain, and a detail of the crease tip. The dashed line is the symmetry axis. Panels (c), (d), and (e) show $b$ and $\beta$, $c$, and $d/R_i$ as functions of $t/T$, respectively. Panel (f) gives the parameters of the perturbation.}
    \label{fig:noninjective-deformation}
\end{figure}
Quasiconvexity at the boundary requires global injectivity to avoid unphysical self-intersections.	However, finite element codes often do not implement algorithms to avoid this effect. In this case, the space of admissible deformations includes non-injective perturbations.

In this section we investigate whether instability can occur at larger stretches $\lambda$ if injectivity is dropped.
We retain the formula \eqref{eq:phicore} for the core and optimise $\kappa$ together with the 39 variables in \eqref{eq:parametri}, subject to $\kappa\geq1$. We initialize $\kappa$ at $1.99$ at $\lambda=0.630$ and use the selected value at each stretch to initialize the next minimisation.
In the transition zone, we allow $b$ to take either sign.

The optimised energy variation is negative through $\lambda=0.666$ (Table~\ref{tab:scan-sign-change}). At that stretch, $\kappa\simeq2.76674$ and the maximum sampled value of $\theta_b$ is approximately $371^\circ$. Thus, the perturbation is not injective. Figure~\ref{fig:noninjective-deformation} shows the perturbed configuration for $0\leq\Theta\leq\pi/2$ to better visualize the region of overlap. There is a boundary layer close to the interface between the core and the transition zone.

\section{Concluding remarks}
\label{sec:conclusioni}
In this work, we have investigated the loss of quasiconvexity at the boundary in incompressible neo-Hookean materials under plane-strain conditions. Our results indicate that quasiconvexity at the boundary is lost whenever the local tangential stretch at a traction-free surface is below or equal to $\lambda^\star\coloneqq 0.640$, in the absence of shear.

Therefore, denoting \citeauthor{biot1963surface}'s \citeyearpar{biot1963surface} threshold  by $\lambda_b$, for $\lambda_b<\lambda\leq\lambda^\star$ the homogeneous plane-strain deformation of a half-plane is linearly stable but is not a strong local minimiser. We also observe that our result is more general and predicts loss of strong local minimality also for nonhomogeneous deformations where, locally, the tangential stretch goes below $\lambda^\star$.

We establish this result by explicitly constructing  incompressible and globally injective perturbations that closely resemble an incipient crease and reduce the elastic energy of the system. Although these perturbations do not possess the regularity required by the theorem of quasiconvexity at the boundary, we have shown that they admit smooth approximations preserving both the kinematic constraints and the convergence of the elastic energy. Our value $\lambda^\star$ provides a lower bound on the critical stretch and is remarkably close to the thresholds for crease nucleation reported in experiments and numerical simulations in compressed slabs ($\lambda\in[0.646,0.65]$, see, for instance, \citealp{gent1999surface,hohlfeld2011unfolding,hong2009formation,wong2010surface}).

To the best of our knowledge, this is the first work in which a criterion for crease nucleation is obtained by explicitly constructing admissible perturbations violating quasiconvexity at the boundary, within the variational framework developed by \citet{ball1984quasiconvexity} and \citet{mac2005necessary}. Our criterion provides a sufficient condition for the loss of strong local minimality of the base state. Considering a broader class of admissible perturbations may therefore yield a sharper bound on the critical stretch.

The works of \citet{ciarletta2018matched,ciarletta2019soft} have provided important insights into the mechanics of crease nucleation and have partly inspired the construction of our perturbations. In particular, the role of the axial compression of the crease core, identified by \citet{ciarletta2018matched}, is corroborated by our results. Interestingly, both previously proposed nucleation thresholds lie below $\lambda^\star$. Since our criterion provides a sufficient condition for the loss of strong local minimality, our findings indicate that crease nucleation, in this variational sense, can occur at lower compressive strains than those predicted by the previous criteria.

Furthermore, when material interpenetration is allowed, we find energy-decreasing perturbations at even lower compressive strains, corresponding to stretches as large as $0.666$. This finding is particularly relevant to finite element simulations, where the absence of appropriate self-contact algorithms may introduce spurious instability mechanisms associated with physically inadmissible deformations.

Our results can also be extended to homogeneously biaxially stretched slabs by considering plane-strain perturbations superimposed on the base deformation. Denoting by $\lambda_1$ and $\lambda_2$ the tangential principal stretches, the relevant control parameter is $\Lambda=\lambda_1\sqrt{\lambda_2}$, as observed by \citet{hong2009formation}.

Future research may address other material instabilities, such as the instability described by \citet{willis1948instability}, as well as the extension of the proposed methodology to other constitutive laws and to base deformations involving shear. From a mathematical perspective, the extension of boundary quasiconvexity to $W^{1,\infty}$ perturbations in incompressible elasticity, as conjectured by \citet{cawte2020surface}, remains an open problem whose resolution would considerably simplify the application of the proposed approach.

\section*{AI statement}
ChatGPT and Codex were used to assist the authors with numerical coding and the formalisation of the arguments in Appendix B. The authors take full responsibility for the content of the manuscript.

\section*{Acknowledgments}
DR acknowledges P. Ciarletta and L. Truskinovsky for having first introduced him to the problem and for fruitful discussions.
The authors acknowledge Gruppo Nazionale per la Fisica Matematica (GNFM) of the Istituto Nazionale di Alta Matematica (INdAM).

\section*{Funding}
The authors acknowledge financial support from the Italian Ministry of University and Research (MUR)
through the grant `Dipartimenti di Eccellenza 2023-2027 (Mathematics Area)'.

\bibliographystyle{apalike}
\bibliography{ref.bib}

\appendix

\section{Global injectivity of the perturbation}
\label{app:iniettività}
\begin{figure}[b!]
    \centering
    \includegraphics[width=0.5\linewidth]{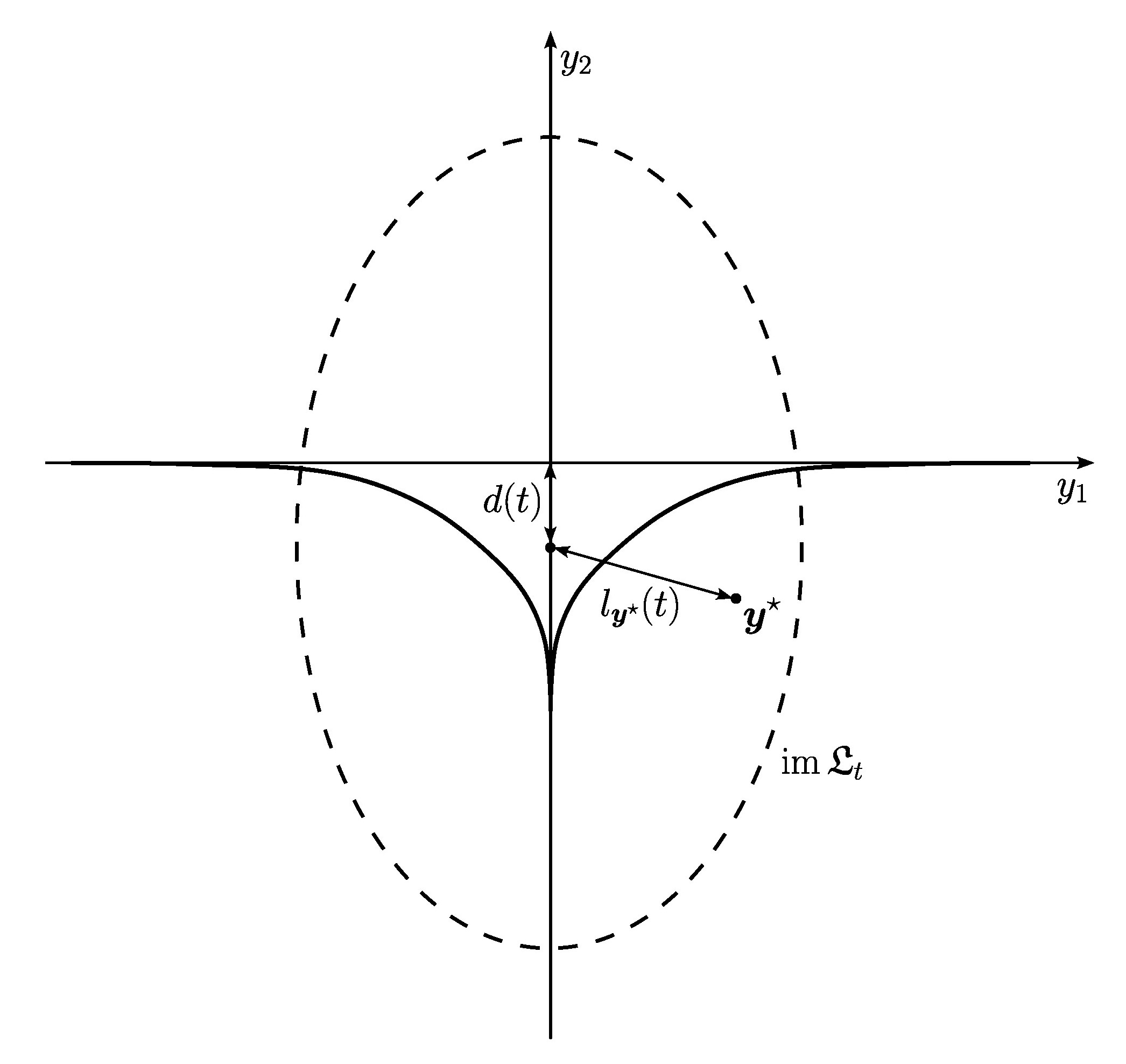}
    \caption{Representation of the construction used in Appendix \ref{app:iniettività}.}
    \label{fig:iniettività}
\end{figure}

We now prove that the admissible functions of the form \eqref{eq:classe} are globally injective.
The core deformation and the base deformation are individually injective on their respective domains. First, we check the injectivity of the perturbation in the transition zone $R_i\le R\le R_o$, and then we extend the proof to global injectivity on the whole domain of the perturbation $\vect{\varphi}$, i.e. the half-plane $H_{\vect{N}}$.
For a given point $\vect{y}^\star$ in the current configuration, we define the functions
\begin{equation}
    \label{eq:leG}
    l_{\vect{y}^\star}(t):=\|\vect{y}^\star+d(t)\vect{e}_2\|,\qquad
    G_{\vect{y}^\star}(t):=\frac{l_{\vect{y}^\star}(t)}{r(t)}-1.
\end{equation}
Whenever $l_{\vect{y}^\star}(t)=0$, we set $G_{\vect{y}^\star}(t)=-1$ by continuity.
In Figure \ref{fig:iniettività} we
illustrate the proposed construction.

\subsection{Injectivity in the transition zone}
\label{sec:iniettivita_trans}
We consider a point in the image of the transition zone, namely the point $\vect{y}^\star$ of the current configuration with material radius $R\in [R_i,R_o]$ and we want to determine how many preimages $\vect{y}^\star$ has in the reference configuration.
We define $\mathfrak{L}_t:[-\pi,\pi]\to\mathbb{R}^2$, with $\mathfrak{L}_t(\cdot)=\widehat{\bm{\varphi}}_\text{tz}(t,\cdot)$. Then, for a given $t\in[0,T]$, using \eqref{eq:leG}, we obtain
$$\vect{y}^\star\in \im\mathfrak{L}_t\quad \Leftrightarrow \quad l_{\vect{y}^\star}(t)= R_i e^t\sqrt{q(t,\theta)}\quad \Leftrightarrow \quad G_{\vect{y}^\star}(t)
    =
    \frac{l_{\vect{y}^\star}(t)}
    {R_i e^t\sqrt{q(t,\theta(t))}}
    -1=0,
$$
where $\im \mathfrak{L}_t$ represents the image of the function $\mathfrak{L}_t$. In particular,  $\im \mathfrak{L}_t$ is a simple closed  curve. Specifically, $\vect{y}^\star$ lies  in the interior of  the region enclosed by $\im \mathfrak{L}_t$ if $G_{\vect{y}^\star}(t)<0$ and in the exterior if $G_{\vect{y}^\star}(t)>0$.

For $l_{\vect{y}^\star}(t)>0$, differentiating the relation
$\vect{y}^\star+d(t)\boldsymbol{e}_2=l_{\vect{y}^\star}(t)\boldsymbol{e}_r(\theta(t))$ with respect to $t$, one gets
$$
    l_{\vect{y}^\star}'(t)=-d'(t)\cos(\theta(t)), \qquad \theta'(t)=\frac{1}{l_{\vect{y}^\star}(t)}d'(t)\sin(\theta(t)).
$$
Using the preceding equations, a direct calculation yields
\begin{equation}
    \label{eq:Gprimo}
    G_{\vect{y}^\star}'(t) =(1+G_{\vect{y}^\star}(t))\left(-1-\frac{
            \partial_t q(t,\theta(t))}{2  q(t,\theta(t))}-\frac{d'(t)}{l_{\vect{y}^\star}(t)}\left(\cos(\theta(t))
        +\frac{
                \partial_\theta q(t,\theta(t))\sin(\theta(t))}{2  q(t,\theta(t))}\right)\right).
\end{equation}
Evaluating \eqref{eq:Gprimo} at a zero, i.e. at a root $\overline{t}$ of $G_{\vect{y}^\star}$, we obtain
\[
    G'_{\vect{y}^\star}(\overline{t}) =-\frac{\partial_\theta H(\overline{t},\theta(\overline{t}))}
    {q(\overline{t},\theta(\overline{t}))}
\]
which is strictly negative
by the constraints \eqref{eq:constraints}.

Then, for every root $\overline{t}$, the derivative of the function $G_{\vect{y}^\star}$ is strictly negative. Thus, in a neighbourhood of $\overline{t}$, $G_{\vect{y}^\star}$ goes from strictly positive to strictly negative values and cannot have more than one root. Then, every current point $\vect{y}^\star$ 	belongs to at most one curve $\mathfrak{L}_t$, and then $R$ is unique. Since $\mathfrak{L}_t$ has no self-intersections, then $\Theta$ is unique. This proves the injectivity of $\vect{\varphi}_\text{tz}$.

\subsection{Global injectivity}
In the core, we have
$$
    \bm{\varphi}_{\text{core}}(\vect{X})=-h\boldsymbol{e}_2+\tens A_\alpha
    \frac{R}{\sqrt{\kappa}}\boldsymbol{e}_r(\kappa\Theta),\quad
    \text{ then } \quad \|\bm{\varphi}_{\text{core}}(\vect{X})+h\boldsymbol{e}_2\|=
    \left\|\tens A_\alpha\frac{R}{\sqrt{\kappa}}\vect{e}_r(\kappa\Theta)\right\|.
$$
Thus the image of the core is  contained in the ellipse defined by
$$
    \left\{\vect{y}\in\mathbb{R}^2\;:\;\|\vect{y}+h\vect{e}_2\|
    \le\left\|\tens A_\alpha\frac{R_i}{\sqrt{\kappa}}\vect{e}_r(\kappa\Theta)\right\|
    \right\}.
$$
Consider a point $\vect{y}^\star$ with material radius in the interval $(0,R_i)$. We can now show that this point does not belong to the image of $\vect{\varphi}_\text{tz}$.
Indeed, we have
$$
    \vect{y}^\star=\bm{\varphi}_{\text{core}}(R,\Theta)
    =
    -h\boldsymbol{e}_2+\tens A_\alpha\frac{R}{\sqrt\kappa}e_r(\kappa\Theta).
$$
Moreover,
$l_{\vect{y}^\star}(0)=\|\vect{y}^\star+h\boldsymbol{e}_2\|$. Therefore,
\begin{equation}
    \label{eq:Gystar}
    G_{\vect{y}^\star}(0)=\dfrac{\|(\vect{y}^\star+h\boldsymbol{e}_2)\|}{\left\|\dfrac{R_i}{\sqrt{\kappa}} \tens{A}_\alpha\vect{e}_r(\kappa\Theta)\right\|}-1=\frac{R}{R_i}-1<0.
\end{equation}
Then, from \eqref{eq:Gystar} and the discussion in \ref{sec:iniettivita_trans} we can conclude that $\vect{y}^\star$ lies in the interior of  the region enclosed by $\im \mathfrak{L}_0$. Since the zeros of $G_{\vect{y}^\star}$ have negative first derivative, then there are no roots for $t\ge 0$.

Thus $\vect{\varphi}$ is injective for $0\leq R\leq R_o$. In an analogous way, 	the same argument shows that $\vect{\varphi}$ is injective for all $R\ge 0$ by considering $\vect{y}^\star$ with $R>R_o$.

\section{Construction of the regularised sequence}
\label{app:regolarizzazione}

Here, we construct a sequence of $C^\infty$ perturbations converging to $\vect{\varphi}$. The main issues are the crease tip of the perturbation ($R=0$), and the interfaces at $R=R_i$ and $R=R_o$.

\subsection{Regularisation of the tip}
We consider a function $\eta\in C^\infty(\mathbb{R})$ defined as
$$\eta(x):=\frac{f(3x-1)}{f(3x-1)+f(2-3x)} \quad \text{with}\quad
    f(u)=\begin{cases}
        e^{-\frac{1}{u}},\quad & u>0,    \\
        0\quad                 & u\le 0.
    \end{cases}
$$
The function $\eta$ is non-decreasing, identically zero for $x<1/3$ and identically one for $x>2/3$.

Let $\varepsilon>0$, $\nu>0$, and $R_-=\varepsilon e^{-\nu}$.  We define $s:=\ln(R/R_-)$, so that $s\in[0,\nu]$ with $R=R_-$ when $s=0$ and $R=\varepsilon$ for $s=\nu$.
We introduce the functions $Q$ and $a$ as
$$
    Q(s):=1-\left(1-\frac{1}{\kappa}\right)\eta\left(\frac{s}{\nu}\right),\quad a(s):=\left(Q(s)+\frac{Q'(s)}{2}\right)^{-1}.
$$
Then $Q(0)=1$, $a(0)=1$, $Q(\nu)=1/\kappa$, $a(\nu)=\kappa$.
We consider a $C^\infty$ approximation of the \cite{singh1965note} deformation, defined as
$$
    \bm{g}_\varepsilon(R,\Theta)=\begin{cases}
        R \boldsymbol{e}_r(\Theta),\quad                                & R\in[0,R_-],           \\
        R\sqrt{Q(s(R))}\boldsymbol{e}_r\left(a(s(R))\Theta\right),\quad & R\in(R_-,\varepsilon), \\
        \dfrac{R}{\sqrt{\kappa}}\boldsymbol{e}_r(\kappa \Theta),\quad   & R\in[\varepsilon,R_i].
    \end{cases}
$$
Then, a regularisation of the perturbation in the core is
\begin{equation}
    \label{eq:phicoreeps}
    \bm{\varphi}^\text{core}_\varepsilon(R,\Theta)=-h\vect{e}_2+\tens A_\alpha\bm{g}_\varepsilon(R,\Theta).
\end{equation}
Indeed, by considering the boundary values of $Q$ and $a$ and since $\eta$ is constant in neighbourhoods of both endpoints, we see that the perturbation \eqref{eq:phicoreeps} is $C^\infty$ for all the points with $R\leq R_i$. We observe that \eqref{eq:phicoreeps} uniformly converges to $\vect{\varphi}_\text{core}$ as $\epsilon\to 0$.

The function $a(s)$ takes values in $[1,2)$. Indeed, we have that
$$
    Q(s)-\frac{1}{\kappa}=\left(1-\eta\left(\frac{s}{\nu}\right)\right)\left(1-\frac{1}{\kappa}\right)\ge 0.
$$
Moreover, we have
$$
    \frac{1}{a(s)}
    =Q(s)-\frac{1}{2\nu}\left(1-\frac{1}{\kappa}\right)
    \eta'\left(\frac{s}{\nu}\right)\geq
    \frac{1}{\kappa}-
    \frac{1}{2\nu}\left(1-\frac{1}{\kappa}\right)\|\eta'\|_\infty=
    \frac{2\nu-(\kappa-1)\|\eta'\|_\infty}{2\kappa\nu},
$$
hence $a(s)$ is positive if
\begin{equation}
    \label{eq:nu_inequality}
    \nu>(\kappa-1)\|\eta'\|_\infty/2.
\end{equation}
Then
$$
    a(s)
    \leq
    \frac{1}{
        \frac1\kappa-
        \frac1{2\nu}\left(1-\frac1\kappa\right)
        \eta'\left(\frac{s}{\nu}\right)}\leq
    \frac{1}{
        \frac1\kappa-
        \frac1{2\nu}\left(1-\frac1\kappa\right)\|\eta'\|_\infty}=
    \frac{2\kappa\nu}
    {2\nu-(\kappa-1)\|\eta'\|_\infty},
$$
and $a(s)<2$ provided that
\begin{equation}
    \label{eq:nu_inequality_2}
    \nu>\frac{\kappa-1}{2-\kappa}\|\eta'\|_\infty \ge 0.
\end{equation}
We remark that this bound satisfies \eqref{eq:nu_inequality}, ensuring the positivity of $a(s)$.
The condition \eqref{eq:nu_inequality_2} also ensures that $\nu$ can be taken sufficiently large so that $R_-<\varepsilon$.

Finally, we have $Q'(s)\le 0$, since
$$
    Q'(s)=-
    \left(1-\frac1\kappa\right)
    \frac1\nu\,\eta'\left(\frac{s}{\nu}\right),
$$
since $\kappa\ge 1$ and $\eta$ is non-decreasing. By construction $Q(s)\le 1$ and therefore
$$
    \frac{1}{a(s)}
    =Q(s)+\frac{Q'(s)}2
    \leq Q(s)\leq 1.
$$
It follows that $a(s)\ge 1$.

It is easy to check that the perturbation \eqref{eq:phicoreeps} is incompressible using the same argument as in Section \ref{sec:matcher}, with $\vect{\xi}=(s,\theta)$.
Moreover,
$$
    \partial_s\|\vect{g}_\varepsilon(R(s),\Theta)\|=R(s)\sqrt{Q(s)}+\frac{R(s)Q'(s)}{2\sqrt{Q(s)}}=\frac{R(s)}{a(s)\sqrt{Q(s)}}>0,
$$
so that $\vect{g}_\varepsilon$ is injective in $R$. Thus, $\vect{g}_\varepsilon$ is injective. Since $\vect{\varphi}^\text{core}_\varepsilon$ is the composition of $\vect{g}_\varepsilon$ with an isochoric linear transformation and a translation, injectivity is preserved.

We finally compute the energy of this regularisation in the interval $[R_-,\varepsilon]$.
With $s\in [0,\nu]$, after some algebra we get
\[
    \nabla\bm{g}_\varepsilon  =\left(\frac{1}{\sqrt{Q(s)}a(s)}\boldsymbol{e}_r(\theta)+\Theta a'(s)\sqrt{Q(s)}\boldsymbol{e}_\theta(\theta)\right)\otimes \boldsymbol{e}_R(\Theta)+a(s)\sqrt{Q(s)}\boldsymbol{e}_\theta(\theta)\otimes \boldsymbol{e}_\Theta(\Theta).
\]
Then
\begin{equation}
    \label{eq:schifo}
    \|\nabla\bm{\varphi}^{\text{core}}_\varepsilon\|^2 = \|\tens{A}_\alpha \nabla\vect{g}_\varepsilon\|^2\leq \|\tens{A}_\alpha\|^2\|\nabla\vect{g}_\varepsilon\|^2=\left(\frac{1}{ Q(s)a^2(s)}+ Q(s)\Theta^2a'^2(s)+Q(s) a^2(s) \right)\left(\alpha^2+\frac{1}{\alpha^2}\right).
\end{equation}
Since $a(s)$, $a'(s)$, and $Q(s)$ are bounded functions uniformly with respect to $\varepsilon$,  then by \eqref{eq:schifo} there exists a constant $C_{\alpha,\kappa}$ independent of $\varepsilon$ such that
\begin{equation}
    \label{eq:convergenza_core}
    |\Delta\mathcal{E}[\bm{\varphi}^\text{core}_\varepsilon; B(\vect{0},R_i)]-\Delta\mathcal{E}[\bm{\varphi}_\text{core}; B(\vect{0},R_i)]|  \le\frac{\mu}{2}\int_0^\varepsilon R \int_{-\frac{\pi}{2}}^{\frac{\pi}{2}} C_{\alpha,\kappa} \,\mathrm{d}\Theta\, \mathrm{d}R =\frac{\mu}{4}\pi C_{\alpha,\kappa}\varepsilon^2.
\end{equation}

Then, for $1\le \kappa<2$ the  core admits a $C^\infty$ and incompressible  regularisation in $B(\vect{0},\varepsilon)$ with an energy variation of the order $O(\mu\varepsilon^2)$.

\subsection{Regularisation at the interfaces}
We now regularise the perturbation in a neighbourhood of $R=R_i$ and $R=R_o$, i.e. $t=0$ and $t=T$. To this end, we introduce two smooth cutoff functions in arbitrarily small neighbourhoods of $t=0$ and $t=T$, of width $\delta$. We set
$$\chi_\delta^-:=\chi\left(\frac{t}{\delta}\right),\quad \chi_\delta^+:=\chi\left(\frac{T-t}{\delta}\right),$$
where $\delta\in(0,T/6)$ and $\chi:\mathbb{R} \rightarrow [0,1]$ is a $C^\infty$ non-decreasing function with $\chi(z)=0$ for $z<1$ and $\chi(z)=1$ for $z>2$.

From the boundary values of the function $c$ and its derivatives, using Taylor expansions we have
$$
    c(t)=O(t^3),\quad
    c'(t)=O(t^2),\quad c''(t)=O(t)
$$
near $0$
and
$$
    c(t)=O((t-T)^3),\quad
    c'(t)=O((t-T)^2),\quad
    c''(t)=O((t-T))
$$
near $T$. So, there exists $C>0$ such that $|\partial_t^jc(t)|\le C\delta^{3-j}$, $j=0,1,2$ near $0$ (and similarly near $T$). Throughout this Appendix, $C$ denotes a generic positive constant whose value may change from step to step.

Similarly to $c$, we can expand the function $d(t)$ near $t=T$ and the function $d(t)-h$ near $t=0$.
We define
$$
    c_\delta(t):=\chi_\delta^-\chi_\delta^+ c(t),\quad d_\delta(t):=h(1-\chi_\delta^-)+\chi_\delta^-\chi_\delta^+ d(t).
$$
For $0\le t\le 2\delta$, we have
$\chi^+_\delta=1$, so
$$
    c_\delta-c=(\chi^-_\delta-1)c.
$$
It follows that, near $t=0$,
\[
    |c_\delta-c|    \le C\delta^3,\qquad|c'_\delta-c'|\leq C\delta^2,\qquad|c''_\delta-c''| \le  C\delta.\]
A similar reasoning can be carried out near $t=T$.
We recall that, far from $t=0$ and $t=T$, $c_\delta=c$. Therefore, we get
$$
    \|c_\delta-c\|_{C^2([0,T])}=\sup_{t\in[0,T]}\|c_\delta-c\|+\sup_{t\in[0,T]}\|c'_\delta-c'\|+\sup_{t\in[0,T]}\|c''_\delta-c''\|\le C\delta.
$$
As regards $d$, we have
$$
    d_\delta-d=(1-\chi_\delta^-)(h-d)-(1-\chi_\delta^+)d.
$$
Near the ends $t=0,T$, we can apply the same reasoning as before, obtaining
$$
    \|c_\delta-c\|_{C^2([0,T])}+\|d_\delta-d\|_{C^2([0,T])}\le  C \delta.
$$
A different argument is required for $\beta$. We require $b_\delta(t):=\beta_\delta(t)+\beta_\delta'(t)/2\geq 0$ in $[0,T]$ and $\beta_\delta(T)=1$.
We recall that, from the boundary conditions \eqref{eq:BC}, $b(0)=b'(0)=0$ and $b'(T)=0$. These conditions allow us to calculate
$$
    2\int_0^T e^{2t}b(t)\,\mathrm{d}t=e^{2T}.
$$
We now define
$$
    \widetilde{b}_\delta(t):=\chi_\delta^-\chi_\delta^+b(t)+1-\chi_\delta^+\ge 0, \quad E_\delta:=2\int_0^T e^{2t}\left(b(t)-\widetilde{b}_\delta(t)\right)\,\mathrm{d}t=e^{2T}-2\int_0^T e^{2t}\widetilde{b}_\delta(t)\,\mathrm{d}t.
$$

We observe that $b''(0)$ and $b''(T)$ are not fixed by the boundary conditions on $\beta$. Taylor series expansions give
\begin{equation}
    \label{eq:Taylor_b_0}
    b(t)=O(t^2),\qquad
    b'(t)=O(t)
\end{equation}
near $t=0$
and
\begin{equation}
    \label{eq:Taylor_b_T}
    b(t)=1+O((t-T)^2),\qquad
    b'(t)=O((t-T))
\end{equation}
near $t=T$. For $0\le t\le 2\delta$, it follows that, near $t=0$,
$$
    |\widetilde{b}_\delta-b|=|(\chi_\delta^- -1) b|
    \le C\delta^2,$$
$$
    |\widetilde{b}'_\delta-b'|\le |(\chi_\delta^-)' b|+|(\chi_\delta^- -1) b'|\le \left|\frac{1}{\delta}\chi'\left(\frac{t}{\delta}\right)\right|C\delta^2 +C \delta\le C\delta.
$$
An analogous computation holds for $t$ near $T$. Thus, we can write
$$
    \|\widetilde{b}_\delta-b\|_{C^1([0,T])}\le C \delta.
$$
Then, $\widetilde{b}_\delta\to b$ in $C^1([0,T])$ as $\delta\to 0$.

We now show that $E_\delta = O(\delta^3)$. Indeed,
$$
    |E_\delta|
    \le
    2\int_0^{2\delta}e^{2t}(1-\chi_\delta^-)|b(t)|\,\mathrm{d}t+
    2\int_{T-2\delta}^T e^{2t}(1-\chi_\delta^+)|b(t)-1|\,\mathrm{d}t
    \le 2e^{2T}
    \left(
    \int_0^{2\delta}|b(t)|\,\mathrm{d}t
    +
    \int_{T-2\delta}^T|1-b(t)|\,\mathrm{d}t
    \right).
$$
From the previous Taylor expansions \eqref{eq:Taylor_b_0}-\eqref{eq:Taylor_b_T}, we get
$$
    |E_\delta|
    \le
    C
    \left(
    \int_0^{2\delta}t^2\,\mathrm{d}t
    +
    \int_{T-2\delta}^T(T-t)^2\,\mathrm{d}t
    \right)=C\delta^3.
$$

We consider now an interval $I$ well-contained in $(0,T)$. There exists a constant $b_\star$ such that $b(t)\ge b_\star> 0$  on $I$. We choose a fixed non-negative $\zeta\in C^\infty_c(I)$ with $2\int_0^T e^{2t}\zeta(t)\,\mathrm{d}t=1$.
We define
$$
    b_\delta(t):=\widetilde{b}_\delta(t)+E_\delta \zeta(t).
$$
We have $\widetilde{b}_\delta\ge 0$ by construction. For $\delta$ sufficiently small, i.e. $\delta < \delta_s$, the support of $\zeta$ is disjoint from the intervals in $t$ where the cutoff functions $\chi_\delta^\pm$  are different from zero and from one. Outside $\operatorname{supp}\zeta$, $b_\delta=\widetilde{b}_\delta\ge  0$, while on $\operatorname{supp}\zeta$ we have $b=\widetilde{b}_\delta$ and it holds
$$b_\delta(t)=b(t)+E_\delta \zeta(t).$$
Then, if $E_\delta\ge 0$, it follows that $
    b_\delta\ge b_\star>0$. Otherwise,
for $E_\delta<0$, for every $t\in\operatorname{supp}\zeta$,
$$
    b_\delta(t)=b(t)+E_\delta\zeta(t)\ge b_\star-|E_\delta|\|\zeta\|_\infty.
$$
Since $|E_\delta|\le C\delta^3$, we can choose $\delta$ in such a way that
\begin{equation}
    \label{eq:deltastar}
    |E_\delta|\|\zeta\|_\infty\le C\delta^3\|\zeta\|_\infty\le\frac{b_\star}{2},\quad \text{by imposing}\quad
    \delta\le
    \delta^\star:=\sqrt[3]{\frac{b_\star}{2C\|\zeta\|_\infty}}
\end{equation}
and finally
$$b_\delta(t)
    \ge b_\star-\frac{b_\star}{2}
    =\frac{b_\star}{2}>0
    \qquad\text{on }\operatorname{supp}\zeta.
$$
Then,
\begin{equation}
    \label{eq:bdeltapositivo}
    b_\delta(t)\ge 0
\end{equation}
on $[0,T]$.
Moreover, $b_\delta(t)$ vanishes near $0$ and is equal to one near $T$.

Finally, $b_\delta$ converges to $b$ in $C^1([0,T])$
since
\begin{equation}
    \label{eq:bdeltatob}
    \|b_\delta-b\|_{C^1([0,T])}
    \le \|\widetilde b_\delta-b\|_{C^1([0,T])}
    +|E_\delta|\|\zeta\|_{C^1([0,T])}
    \le C\delta.
\end{equation}
In addition,
\begin{equation}
    \label{eq:e2Tbdelta}
    2\int_0^T e^{2t}b_\delta(t)\,\mathrm{d}t
    =2\int_0^T e^{2t}\widetilde b_\delta(t)\,\mathrm{d}t
    +E_\delta\,2\int_0^T e^{2t}\zeta(t)\,\mathrm{d}t=e^{2T}.
\end{equation}
We introduce
\begin{equation}
    \label{eq:defbetadelta}
    \beta_\delta(t):=2e^{-2t}\int_0^t e^{2s}b_\delta(s)\,\mathrm{d}s,
\end{equation}
and we naturally have
$\beta_\delta(0)=0$. Moreover, $\beta_\delta(T)=1$ by \eqref{eq:e2Tbdelta}.  By construction, $\beta_\delta$, $b_\delta$, and $\widetilde{b}_\delta$ are constant in a neighbourhood of $0$ and $T$.
We have
\begin{equation}
    \label{eq:bdeltacomeb}
    \beta_\delta+\frac{1}{2}\beta_\delta'=b_\delta.
\end{equation}

Subtracting \eqref{eq:b} from \eqref{eq:bdeltacomeb}, we get
\begin{equation}
    \label{eq:quellequazione}
    \beta_\delta-\beta+\frac{1}{2}\left(\beta_\delta-\beta\right)'=b_\delta-b.
\end{equation}
The structure of \eqref{eq:quellequazione} is precisely the same as that of \eqref{eq:bdeltacomeb}. Thus, similarly to \eqref{eq:defbetadelta}, we can write $\beta_\delta-\beta$ as
\begin{equation}
    \label{eq:betadeltamenobeta}
    (\beta_\delta-\beta)(t)
    =2e^{-2t}\int_0^t e^{2s}(b_\delta-b)(s)\,\mathrm{d}s.
\end{equation}
Therefore,
\begin{equation}
    \label{eq:betadeltamenobetaprimo}
    \|\beta_\delta-\beta\|_\infty
    \le 2 \|b_\delta-b\|_\infty e^{-2t}\int_0^t e^{2s}\,\mathrm{d}s=\|b_\delta-b\|_\infty (1-e^{-2t})\le  \|b_\delta-b\|_\infty.
\end{equation}
Combining  \eqref{eq:quellequazione} and \eqref{eq:betadeltamenobetaprimo}, we get
$$
    \|(\beta_\delta-\beta)'\|
    \le 2\|b_\delta-b\|_\infty+2\|\beta_\delta-\beta\|_\infty\le 4\|b_\delta-b\|_\infty.
$$
Furthermore, differentiating \eqref{eq:quellequazione}, we get
$$
    (\beta_\delta-\beta)''(t)
    =2(b_\delta-b)'(t)-4(b_\delta-b)(t)+4(\beta_\delta-\beta)(t)
$$
and so, by using again \eqref{eq:betadeltamenobetaprimo}, we get
$$
    \|(\beta_\delta-\beta)''\|_\infty
    \le 2\|b'_\delta-b'\|_\infty+8\|b_\delta-b\|_\infty.
$$
Then,
$$
    \|\beta_\delta-\beta\|_{C^2([0,T])}\le C\|b_\delta-b\|_{C^1([0,T])}.
$$

Summarizing, we have obtained
\begin{equation}
    \label{eq:convergenzad}(\beta_\delta,c_\delta,d_\delta) \rightarrow (\beta,c,d) \quad\text{in }C^2([0,T]),\qquad b_\delta \rightarrow b \quad\text{in }C^1([0,T]).
\end{equation}
Similarly to \eqref{eq:Hq}, we can now introduce the regularised functions
\begin{equation}
    \label{eq:Hqdelta}
    \Theta=H_\delta(t,\theta_\delta),\quad \text{and}\quad r_\delta=R(t)\sqrt{q_\delta(t,\theta_\delta)}.
\end{equation}
Here, $(r_\delta,\theta_\delta)$ are the current coordinates according to the frame introduced in Section~\ref{sec:matcher}. The functions $H_\delta$ and $q_\delta$ are constructed similarly to $H$ and $q$ by
\begin{small}
    \begin{equation}
        \begin{aligned}
            q_\delta(t,\theta_\delta) & =\beta_\delta(t)\Phi(\theta_\delta;\lambda,1)+(1-\beta_\delta(t))\Phi(\theta_\delta;\alpha,\kappa)+c_\delta(t)\cos(2\theta_\delta),                                                                                                                                     \\
            H_\delta(t,\theta_\delta) & =\Xi(\theta_\delta;\alpha,\kappa)+b_\delta(t)(\Xi(\theta_\delta;\lambda,1)-\Xi(\theta_\delta;\alpha,\kappa))+\left(\frac{c_\delta(t)}{2}+\frac{c_\delta'(t)}{4}\right)\sin(2\theta_\delta)+\frac{d'_\delta(t)}{R(t)}\sqrt{q_\delta(t,\theta_\delta)}\sin \theta_\delta.
        \end{aligned}
    \end{equation}
\end{small}
We observe that both $(H,q)$ and $(H_\delta,q_\delta)$ share the same domain $[0,T]\times[-\pi,\pi]$.
Then, for all $(\bar{t},\bar{\theta})\in[0,T]\times[-\pi,\pi]$ we have
$$
    q_\delta(\bar{t},\bar{\theta})-q(\bar{t},\bar{\theta})=(\beta_\delta(\bar t)-\beta(\bar t))\Phi(\bar \theta;\lambda,1)+(\beta(\bar t)-\beta_\delta(\bar t))\Phi(\bar \theta;\alpha,\kappa)+(c_\delta(\bar t)-c(\bar t))\cos(2\bar\theta)
$$
and the difference converges uniformly to zero as $\delta\to0$.
We also have
$$
    \begin{aligned}
        \partial_{\bar{t}} q_\delta(\bar{t},\bar{\theta})-\partial_{\bar{t}}  q(\bar t,\bar \theta)                       & =(\beta_\delta'(\bar t)-\beta'(\bar t))\Phi(\bar \theta;\lambda,1)+(\beta'(\bar t)-\beta_\delta'(\bar t))\Phi(\bar \theta;\alpha,\kappa)+(c_\delta'(\bar t)-c'(\bar t))\cos(2\bar \theta)       \\
        \partial_{\bar \theta} q_\delta(\bar t,\bar \theta)-\partial_{\bar \theta} q(\bar t,\bar \theta)                  & =(\beta_\delta(\bar t)-\beta(\bar t))\Phi'(\bar \theta;\lambda,1)+(\beta(\bar t)-\beta_\delta(\bar t))\Phi'(\bar \theta;\alpha,\kappa)-2(c_\delta(\bar t)-c(\bar t))\sin(2\bar\theta)           \\
        \partial_{\bar t\bar t}q_\delta(\bar t,\bar \theta)-\partial_{\bar t\bar t} q(\bar t,\bar \theta)                 & =(\beta_\delta''(\bar t)-\beta''(\bar t))\Phi(\bar \theta;\lambda,1)+(\beta''(\bar t)-\beta_\delta''(\bar t))\Phi(\bar \theta;\alpha,\kappa)+(c_\delta''(\bar t)-c''(\bar t))\cos(2\bar \theta) \\
        \partial_{\bar\theta\bar\theta} q_\delta(\bar t,\bar\theta)-\partial_{\bar\theta\bar\theta} q(\bar t,\bar \theta) & =(\beta_\delta(\bar t)-\beta(\bar t))\Phi''(\bar \theta;\lambda,1)+(\beta(\bar t)-\beta_\delta(\bar t))\Phi''(\bar \theta;\alpha,\kappa)-4(c_\delta(\bar t)-c(\bar t))\cos(2\bar\theta)         \\
        \partial_{\bar t\bar\theta} q_\delta(\bar t,\bar\theta)-\partial_{\bar t\bar\theta} q(\bar t,\bar \theta)         & =(\beta_\delta'(\bar t)-\beta'(\bar t))\Phi'(\bar \theta;\lambda,1)+(\beta'(\bar t)-\beta_\delta'(\bar t))\Phi'(\bar \theta;\alpha,\kappa)-2(c'_\delta(\bar t)-c'(\bar t))\sin(2\bar \theta)
    \end{aligned}
$$
and all of them converge uniformly to zero thanks to the convergences of $\beta_\delta$ and $c_\delta$.
Thus, it follows
\begin{equation}
    \label{eq:convergenzaq}
    q_\delta\to q
    \quad\text{in }C^2([0,T]\times[-\pi,\pi]).
\end{equation}
By a similar reasoning, we prove that $H_\delta$ converges to $H$ in $C^1([0,T]\times[-\pi,\pi])$. We remark that $H_\delta$ is well-defined and $C^\infty([0,T]\times[-\pi,\pi])$. To this end, we have to verify that $q_\delta(\bar t,\bar \theta)>0$.

Since $q(\bar t,\bar \theta)>0$ on $[0,T]\times[-\pi,\pi]$ and $q$ is continuous on a compact set, there exists
\[
    q^\star = \min_{[0,T]\times[-\pi,\pi]} q(\bar t,\bar \theta)>0.
\]
From the convergence of $q_\delta$ to $q$ in $C^2([0,T]\times[-\pi,\pi])$, we know that
$\|q_\delta-q\|_{\infty}
    \rightarrow 0$. So there exists a sufficiently small $\delta_q>0$ such that for every $\delta\in(0,\delta_q)$, we have $$\|q_\delta-q\|_{\infty}
    <\frac{q^\star}{2}.$$ Then, for any pair $(\bar t,\bar \theta)$, we have $
    |q_\delta(\bar t,\bar \theta)-q(\bar t,\bar \theta)|
    <\frac{q^\star}{2}
$. Therefore
\begin{equation}
    \label{eq:qdeltapositivo}
    q_\delta(\bar t,\bar \theta)\ge\frac{q^\star}{2}>0,\qquad \forall (\bar t,\bar \theta)\in [0,T]\times[-\pi,\pi], \qquad\delta \in (0,\delta_q).
\end{equation}
We now construct the whole regularised perturbation $\bm{\varphi}_\delta$ and prove that it is close to the perturbation $\bm{\varphi}$ in a suitable topology.

Analogously to the relation $\theta = f(t,\Theta)$ introduced in \eqref{eq:deftheta}, we introduce the function $f_\delta$ such that
$\theta_\delta=f_\delta(t,\Theta)$.

In what follows, we restrict our attention to the domain
\[
    (t,\Theta)\in\left\{[0,T]\times\left[-\frac{\pi}{2},\frac{\pi}{2}\right]\right\}.
\]
The function $f_\delta$ is $C^\infty$. Indeed, we can define
$$F(t,\Theta,\theta):=H_\delta(t,\theta)-\Theta.$$
Since $0<\partial_\theta H_\delta=\partial_\theta F$, by the Implicit Function Theorem, we obtain $\theta_\delta=f_\delta(t,\Theta)$. In particular, $\theta_\delta$ inherits the same regularity as $H_\delta$.

In addition, we have
$$H_\delta(t, f_\delta(t,\Theta))=\Theta=H(t,f(t,\Theta))$$
and then we can subtract $H_\delta(t, f(t,\Theta))$ from both sides
$$
    H_\delta(t, f_\delta(t,\Theta)) - H_\delta(t, f(t,\Theta))=H(t,f(t,\Theta)) - H_\delta(t, f(t,\Theta)).
$$
We can apply the mean value theorem to the left-hand side: since $H_\delta$ is continuous and smooth, there exists $\theta^*\in(\theta,\theta_\delta)$ such that
$$
    \partial_\theta H_\delta(t,\theta^*)
    (f_\delta(t,\Theta)-f(t,\Theta))=H(t,f(t,\Theta))-H_\delta(t,f(t,\Theta)).
$$
From \eqref{eq:delta_vin_H}, by taking the absolute value of the relation above we get
$$
    \frac{m}{2}
    |(f_\delta(t,\Theta)-f(t,\Theta))|\le |H(t,f(t,\Theta))-H_\delta(t,f(t,\Theta))|
    \le
    \|H_\delta-H\|_{C^0([0,T]\times[-\pi,\pi])},
$$
and finally
$$
    \|f_\delta-f\|_{C^0([0,T]\times\left[-\frac{\pi}{2},\frac{\pi}{2}\right])}
    \le
    \frac{2}{m}
    \|H_\delta-H\|_{C^0([0,T]\times[-\pi,\pi])}.
$$
Since $H_\delta$ converges to $H$ in $C^1([0,T]\times[-\pi,\pi])$, $f_\delta\to f$ in $C^0([0,T]\times\left[-\pi/2,\pi/2\right])$.

We now analyse the derivatives of $f_\delta$.
Since $\partial_\Theta f_\delta$ is the inverse of $\partial_{\theta_\delta} H_\delta$, we can evaluate the following expression at a generic point $( t, \Theta)$, obtaining
\begin{small}
    $$
        \partial_{ \theta_\delta} H_\delta(t,f_\delta( t, \Theta))
        -\partial_\theta H(t,f(t,\Theta))=
        \partial_{\theta_\delta} H_\delta(t,f_\delta(t,\Theta))
        -\partial_\theta H(t,f_\delta(t,\Theta))
        +\partial_\theta H(t,f_\delta(t,\Theta))
        -\partial_\theta H(t,f(t,\Theta)).
    $$
\end{small}
The first two terms on the right-hand side converge to zero uniformly by the convergence of $H_\delta$ to $H$, while the remaining two terms also converge uniformly to zero since $\partial_\theta H$ is uniformly continuous on its compact domain and $f_\delta\to f$.
Thus,
$$
    \partial_\Theta f_\delta
    \rightarrow
    \partial_\Theta f
$$
uniformly in $C^0$.

As in \eqref{eq:diff_H_t_theta}, we obtain
\begin{equation}
    \label{eq:diff_H_delta_t_theta}
    \partial_t f_\delta = -\frac{\partial_t H_\delta}{\partial_{\theta_\delta} H_\delta}.
\end{equation}
We already proved that the denominator of \eqref{eq:diff_H_delta_t_theta} converges uniformly to the one of \eqref{eq:diff_H_t_theta}. Similarly, $\partial_t H_\delta$ converges uniformly to $\partial_t H$. Thus, we have
$$
    \partial_t f_\delta
    \rightarrow
    \partial_t f
    \qquad{\text{in } C^0}.
$$
We can conclude that
\begin{equation}
    \label{eq:convergenzaf}
    f_\delta\to f\qquad \text{in $C^1$.}
\end{equation}

We denote by $\vect{\varphi}^\text{tz}_\delta$ the regularised perturbation in the transition zone, defined as
\begin{equation}
    \label{eq:phitzdelta}
    \vect{\varphi}^\text{tz}_\delta(\vect{X})=-d_\delta(t)\boldsymbol{e}_2+R(t)\sqrt{q_\delta(t,\theta_\delta)}\boldsymbol{e}_r(\theta_\delta)
\end{equation}
We now prove that $\bm{\varphi}^{\text{tz}}_\delta\to \bm{\varphi}_\text{tz}$ in $C^1$. By the convergence of $q_\delta$, $d_\delta$, and
$f_\delta$ (as shown in \eqref{eq:convergenzaq}, \eqref{eq:convergenzad}, and \eqref{eq:convergenzaf}, respectively) it follows that
$$
    \bm{\varphi}^{\text{tz}}_\delta\to \bm{\varphi}_\text{tz}\in C^0.
$$
Furthermore,
\begin{align*}
    \partial_t\bm{\varphi}^{\text{tz}}_{\delta}
     & =-d'_\delta(t)\boldsymbol{e}_2+R(t)\sqrt{q_\delta(t,\theta_\delta)}\boldsymbol{e}_r(\theta_\delta)+ \\
     & \qquad+R(t)\Bigg[
        \frac{\partial_t q_\delta(t,\theta_\delta)}
        {2\sqrt{q_\delta(t,\theta_\delta)}}
        \,\boldsymbol{e}_r(\theta_\delta)+\Bigg(\frac{\partial_{\theta_\delta} q_\delta(t,\theta_\delta)}
        {2\sqrt{q_\delta(t,\theta_\delta)}}
        \,\boldsymbol{e}_r(\theta_\delta)+\sqrt{q_\delta(t,\theta_\delta)}\,\boldsymbol{e}_\theta(\theta_\delta)
    \Bigg)\partial_t f_\delta(t,\Theta)\Bigg],                                                             \\
    \partial_\Theta\bm{\varphi}^\text{tz}_{\delta}
     & =R(t)\Bigg[
        \frac{\partial_\theta q_\delta(t,\theta_\delta)}
        {2\sqrt{q_\delta(t,\theta_\delta)}}
        \,\boldsymbol{e}_r(\theta_\delta)+\sqrt{q_\delta(t,\theta_\delta)}\,\boldsymbol{e}_\theta(\theta_\delta)
        \Bigg]\partial_\Theta f_\delta(t,\Theta).
\end{align*}
The denominator is positive and, by the convergence of $q_\delta$, $d_\delta$, and
$f_\delta$, we obtain
\begin{equation}
    \label{eq:convergenzaphi}
    \left\{
    \begin{aligned}
         & \partial_t\bm{\varphi}^\text{tz}_{\delta}\to \partial_t\bm{\varphi}_\text{tz}           &  & \text{in $C^0$}, \\
         & \partial_\Theta\bm{\varphi}^\text{tz}_{\delta}\to \partial_\Theta\bm{\varphi}_\text{tz} &  & \text{in $C^0$},
    \end{aligned}
    \right.\quad\Rightarrow\quad\bm{\varphi}^{\text{tz}}_{\delta}\to \bm{\varphi}_\text{tz}\quad \text{in $C^1$}.
\end{equation}

The convergence \eqref{eq:convergenzaphi} in $C^1$ implies the uniform convergence
$$
    \nabla\varphi^{\text{tz}}_{\delta}\to\nabla\varphi_\text{tz}\quad \text{and hence}\quad \|\nabla\varphi^{\text{tz}}_{\delta}\|^2\to\|\nabla\varphi_\text{tz}\|^2.
$$
Then, we have
$$
    \int_{B(\vect{0},R_o)\setminus B(\vect{0},R_i)}\|\nabla\varphi^\text{tz}_{\delta}\|^2\,R\,\mathrm{d}R\,\mathrm{d}\Theta
    \rightarrow
    \int_{B(\vect{0},R_o)\setminus B(\vect{0},R_i)} \|\nabla\varphi_\text{tz}\|^2\,R\,\mathrm{d}R\,\mathrm{d}\Theta,
$$
therefore
\begin{equation}
    \label{eq:convergenza_tz}
    \Delta \mathcal{E} [\bm{\varphi}^{\text{tz}}_{\delta};B(\vect{0},R_o)\setminus B(\vect{0},R_i)]\to \Delta \mathcal{E} [\bm{\varphi}_\text{tz};B(\vect{0},R_o)\setminus B(\vect{0},R_i)].
\end{equation}

Thus, the regularised perturbation is defined analogously to \eqref{eq:classe},
\begin{equation}
    \label{eq:classe_reg}
    \bm{\varphi}_{\epsilon,\delta}(\boldsymbol{X})=\begin{cases}
        \bm{\varphi}^{\text{core}}_\epsilon(\boldsymbol{X})\quad & 0\le R\le R_i, \\
        \bm{\varphi}^\text{tz}_\delta(\boldsymbol{X})\quad       & R_i<R<R_o,     \\
        \tens F_0\boldsymbol{X}\quad                             & R\ge R_o.
    \end{cases}
\end{equation}
It is $C^\infty$ on the whole domain, is incompressible and converges to $\vect{\varphi}$ in $C^0$ and in $C^1$ on compact subsets away from the origin.

\subsection{Preservation of the constraints under regularisation}
The regularised functions $b_\delta$, $q_\delta$ and $H_\delta$ must satisfy the constraints
\begin{equation}
    \label{eq:constraintsdelta}
    \begin{cases}
        q_\delta(\bar t,\bar \theta)>0                        \\
        \partial_{\bar \theta} H_\delta(\bar t,\bar \theta)>0 \\
        b_\delta(\bar t)\ge 0
    \end{cases}
\end{equation}
for $\bar t\in [0,T]$ and for $\bar \theta\in[-\pi,\pi]$. The first and the third have already been established in the derivation of \eqref{eq:qdeltapositivo} and \eqref{eq:bdeltapositivo}, respectively.

As regards the second  constraint, one can proceed as was done above for $q$: having a continuous function on a compact set, there exists a strictly positive constant
$m$ such that
$$
    \partial_{\bar \theta}
    H(\bar t,\bar \theta)\ge m>0 \quad \text{on }[0,T]\times [-\pi,\pi].
$$
Then, from the convergence of $H_\delta$ in $C^1([0,T]\times[-\pi,\pi])$, we can choose $\delta$ sufficiently small in such a way that
$$
    \|\partial_{\bar \theta} H_\delta-\partial_{\bar \theta} H\|_\infty
    <\frac{m}{2},
$$
for every $\delta\in(0,\delta_H)$.
Thus
\begin{equation}
    \label{eq:delta_vin_H}
    \partial_{\bar \theta }H_\delta\ge\frac{m}{2}>0,\qquad 0<\delta<\delta_H.
\end{equation}
Given the conditions \eqref{eq:deltastar}, \eqref{eq:qdeltapositivo}, and \eqref{eq:delta_vin_H}, the overall bound on $\delta$ reads
$$\delta\in\left(0,\min\left\{\delta^\star,\delta_q,\delta_H,\frac{T}{6},\delta_s\right\}\right).$$

Combining \eqref{eq:convergenza_core}, $\eqref{eq:convergenza_tz}$, and \eqref{eq:constraintsdelta}, we get
$$
    \Delta \mathcal{E} [\bm{\varphi}_{\epsilon,\delta};B(\vect{0},R_o)]\to \Delta \mathcal{E} [\bm{\varphi};B(\vect{0},R_o)]
$$
so that the sign of the energy is preserved by the regularisation for $\delta$ and $\varepsilon$ small enough. Thus, if $\Delta \mathcal{E} [\bm{\varphi};B(\vect{0},R_o)]<0$, quasiconvexity at the boundary is lost.

\end{document}